\documentclass[aps,prl,reprint,superscriptaddress,amsmath,amssymb,floatfix]{revtex4-2}
\usepackage[T1]{fontenc}
\usepackage{txfonts}
\usepackage{xcolor}
\definecolor{refblue}{HTML}{15499A}
\usepackage{graphicx,microtype,tikz}
\definecolor{navy}{HTML}{142E42}
\definecolor{ocean}{HTML}{006F68}
\definecolor{rust}{HTML}{B44217}

\usepackage[unicode,colorlinks=true,linkcolor=refblue,citecolor=refblue,urlcolor=refblue,bookmarksnumbered]{hyperref}
\hypersetup{
 pdftitle={NP-hardness of choosing optimal Gaussian probe light in quantum metrology},
 pdfauthor={Kunwar Kalra and Vitaly V. Kocharovsky},
 pdfsubject={Letter | Quantum metrology},
 pdfkeywords={quantum metrology, Gaussian states, quantum Fisher information, Max-Cut}
}
\begin{document}
\title{NP-Hardness of Choosing Optimal Gaussian Probe Light in Quantum Metrology}
\author{Kunwar Kalra}
\affiliation{Department of Mathematics, Texas A\&M University, College Station, Texas 77843, USA}
\author{Vitaly V. Kocharovsky}
\affiliation{Department of Physics and Astronomy, Texas A\&M University, College Station, Texas 77843, USA}
\begin{abstract}
We study Gaussian probes of fixed mean photon number in interferometers with uniform loss at calibration. At zero or unit transmission, one mode suffices to maximize the pointwise quantum Fisher information for an optical phase. We show that at every fixed intermediate transmission, computing this maximum to a sufficiently small fixed relative error is NP-hard. We establish NP-hardness by encoding Max-Cut, the ground-state problem of an antiferromagnetic Ising model, into the choice of optimal Gaussian probe light.
When many paths share one phase, interference between photon pairs can encode the maximum cut of a graph. In a two-arm interferometer, the problem remains NP-hard even if we collect one output bank in full and any fixed fraction below $100\%$ of the power in each remaining mode. At uniform transmission, if the phase acts once on a bounded number of modes, we give a polynomial-time algorithm for any fixed relative accuracy.
\end{abstract}
\maketitle

\emph{Introduction.---}How precisely can an interferometer measure a phase at a fixed mean photon number? The answer depends on two choices~\cite{GLM,Degen}. For a specified input, optimizing the measurement on the outgoing light gives the quantum Fisher information (QFI) for local estimation of that phase~\cite{BC}. Finding the best achievable precision requires a second optimization over the states of the probe that illuminates the interferometer.

For coherent light this second optimization has a simple physical solution. Illuminate the interferometer with the wavefront whose transmitted field changes fastest. A singular vector gives that wavefront~\cite{Bouchet}. In a lossless interferometer the optimum over all Gaussian states is also accessible. One squeezes a single eigenmode of the generator~\cite{Matsubara}. At complete extinction a single coherent mode suffices. The output is then vacuum, yet its mean field can change to first order. In reality, transmission is always partial, and the phase can change both the field pattern and the fraction of power collected. Which modes should then share the photons, and which fluctuations should be correlated?

Semidefinite programs optimize finite-dimensional metrological strategies~\cite{Altherr,Liu}. Hayashi and Ouyang formulate multiparameter probe optimization as a conic program~\cite{Hayashi}. For an optical network the dimension entering such programs matters. Even a cutoff of $R$ photons in $m$ modes leaves $\binom{m+R}{R}$ basis states, and a mean photon budget imposes no such cutoff. Gaussian probes offer a much shorter description. Their moments contain only $O(m^2)$ real numbers, and a linear system suffices to evaluate their QFI~\cite{Monras,Nichols}. Does this economy extend to finding the best probe or is this already NP-hard?

In this Letter we show that at any fixed partial transmission, approximating the optimal QFI for one phase is NP-hard, by constructing worst-case instances whose optimal QFI distinguishes two ranges of the maximum cut of a cubic graph. At uniform transmission a phase acting once on a bounded number of modes admits efficient approximation. Conlon \emph{et al.}~\cite{Conlon} proved that deciding whether single-copy measurements attain a multiparameter bound is NP-hard, even with an inverse-polynomial gap in total variance. Here, we optimize QFI over the input probe for a single parameter with a relative gap independent of the mode count; hardness thus arises even without measurement incompatibility.

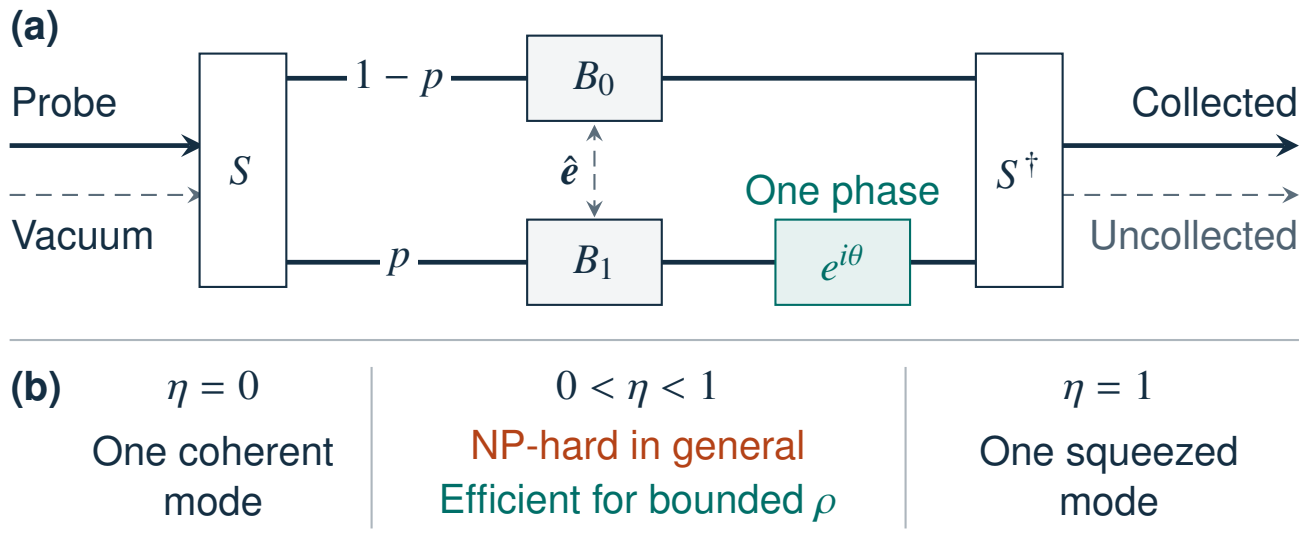
\begin{figure}[t]
\centering
\resizebox{.99\columnwidth}{!}{%
\begin{tikzpicture}[x=1cm,y=1cm,font=\sffamily\footnotesize,text=navy,>=stealth,
  beam/.style={navy,line width=.9pt},
  env/.style={navy!70,densely dashed,thin},
  optic/.style={draw=navy,fill=navy!5,minimum width=9mm,minimum height=5.7mm,inner sep=1pt},
  tag/.style={font=\sffamily\bfseries\footnotesize,anchor=west,inner sep=0pt}]
\node[tag] at (0,1.36) {(a)};
\node[anchor=west,inner sep=0pt] at (0,.87) {Probe};
\node[anchor=west,inner sep=0pt] at (0,-.02) {Vacuum};
\node[anchor=east,inner sep=0pt] at (8.62,.87) {Collected};
\node[anchor=east,inner sep=0pt,text=navy!75] at (8.62,-.02) {Uncollected};
\draw[beam,->] (0,.58)--(1.30,.58);
\draw[env,->] (0,.25)--(1.30,.25);
\draw[beam,->] (7.01,.58)--(8.62,.58);
\draw[env,->] (7.01,.25)--(8.62,.25);
\draw[beam] (1.56,1.03)--(6.75,1.03);
\draw[beam] (1.56,-.20)--(6.75,-.20);
\foreach \x/\t in {1.56/S,6.75/S^\dagger}{
 \node[optic,minimum height=15.6mm,minimum width=5.8mm,fill=white] at (\x,.415) {$\t$};}
\node[optic] at (3.91,1.03) {$B_0$};
\node[optic] at (3.91,-.20) {$B_1$};
\node[optic,fill=ocean!10,draw=ocean,text=ocean] at (5.57,-.20) {$e^{i\theta}$};
\node[inner sep=1.25pt,fill=white] at (2.60,1.03) {$1-p$};
\node[inner sep=1.25pt,fill=white] at (2.60,-.20) {$p$};
\node[text=ocean,inner sep=0pt] at (5.57,.26) {One phase};
\draw[env,->] (3.91,.44)--(3.91,.72);
\draw[env,->] (3.91,.39)--(3.91,.10);
\node[anchor=east,inner sep=2pt] at (3.89,.415) {$\hat{\boldsymbol e}$};
\draw[navy!35] (0,-.72)--(8.62,-.72);
\node[tag] at (0,-1.05) {(b)};
\foreach \x/\val in {1.36/0,7.35/1} {\node[inner sep=0pt] at (\x,-1.05) {$\eta=\val$};}
\node at (4.20,-1.05) {$0<\eta<1$};
\node[align=center] at (1.36,-1.63) {One coherent\\mode};
\node[align=center] at (7.35,-1.63) {One squeezed\\mode};
\node[text=rust] at (4.20,-1.45) {NP-hard in general};
\node[text=ocean] at (4.20,-1.81) {Efficient for bounded $\rho$};
\foreach \x in {2.42,5.99} {\draw[navy!35] (\x,-.90)--(\x,-1.98);}
\end{tikzpicture}}
\caption{(a) Each arm carries $m$ modes. A common phase $\theta$ acts on the lower arm. Only the upper outputs are collected here. The passive networks $B_0,B_1$ couple to vacuum modes $\hat{\boldsymbol e}$. (b) Gaussian probe design at uniform power transmission $\eta$. Bounded stable rank $\rho$ of the response permits efficient approximation at every fixed relative accuracy.}
\label{fig:device}
\end{figure}

\emph{Optical model.---}Let $T(\theta)$ map incident to collected field amplitudes. Write $T=T(0)$ and $D=\partial_\theta T(0)$ at calibration. For input and collected annihilation operators $\hat{\boldsymbol a},\hat{\boldsymbol b}$ and vacuum modes $\hat{\boldsymbol e}$ entering the unused ports, a passive device obeys
\begin{equation}
 \hat{\boldsymbol b}=T(\theta)\hat{\boldsymbol a}
 +L(\theta)\hat{\boldsymbol e},
 \label{eq:model}
\end{equation}
where passivity requires
$L(\theta)L(\theta)^\dagger =I-T(\theta)T(\theta)^\dagger$ for any value of the phase parameter $\theta$. We allow a phase reference and any $m$-mode Gaussian state with at most $N$ photons on average, including displacement, squeezing, entanglement, and mixedness. 
For one use of the device we allow arbitrary joint measurements on the collected modes. No idler or preparation record is retained.

Let $F_{\rm G}^\star$ be the supremum of the pointwise symmetric-logarithmic-derivative QFI at calibration~\cite{Rank}. For $\nu$ independent trials the variance of a locally unbiased estimate is at least $1/(\nu F_{\rm G}^\star)$. 
To prove NP-hardness, it suffices to consider a model $T=\tau I$ at calibration, with field transmission $\tau$, power transmission $\eta=\tau^2$, and loss $\delta=1-\eta$. Every wavefront delivers the same power fraction $\eta$ to the receiver, even for $\eta$ arbitrarily close to one. We use $\|\cdot\|$ for the largest singular value; $I$ is the identity matrix.

\begin{figure*}[t]
\centering
\resizebox{.985\textwidth}{!}{%
\begin{tikzpicture}[x=1cm,y=1cm,font=\sffamily\small,>=stealth,
   terminal/.style={draw=navy,fill=white,circle,minimum size=6.6mm,inner sep=0.5pt},
   same/.style={draw=ocean,line width=1.2pt},
   opp/.style={draw=rust,dashed,line width=1.2pt},
   head/.style={anchor=west,font=\sffamily\bfseries\small,text=navy},
   lab/.style={font=\sffamily\footnotesize,text=navy}]
\node[head] at (-.28,3.60) {(a) Pair interference};
\node[terminal] (ia) at (.38,2.68) {$iA$};
\node[terminal,fill=ocean!10] (ib) at (.38,.90) {$iB$};
\node[terminal,fill=ocean!10] (ja) at (3.18,2.68) {$jA$};
\node[terminal] (jb) at (3.18,.90) {$jB$};
\draw[navy,very thick] (ia)--node[lab,right] {$\phi_i$}(ib);
\draw[navy,very thick] (ja)--node[lab,left] {$\phi_j$}(jb);
\draw[<->,navy,thick] (ia)--node[above,lab] {$g$}(ja);
\draw[<->,navy,thick] (ib)--node[below,lab] {$\sigma g$}(jb);
\draw[ocean,densely dotted,thick] (ib)--(ja);
\node[lab] at (1.78,-.16) {Two pair sources};
\begin{scope}[xshift=4.45cm]
\node[head] at (-.18,3.60) {(b) Competing paths};
\node[terminal] (v) at (1.64,.57) {$i$};
\node[terminal] (q) at (1.64,2.85) {$r_i$};
\node[terminal] (u) at (.27,1.71) {$a_i$};
\node[terminal] (w) at (3.01,1.71) {$b_i$};
\draw[same] (v)--(u); \draw[same] (u)--(q);
\draw[same] (v)--(w); \draw[opp] (w)--(q);
\node[lab,anchor=west] at (2.05,2.85) {Reference};
\node[lab,anchor=west] at (2.05,.57) {Vertex};
\end{scope}
\begin{scope}[xshift=9.14cm]
\node[head] at (-.31,3.60) {(c) Optimal phases};
\draw[navy,->] (0,.56)--(3.91,.56);
\draw[navy,->] (0,.56)--(0,3.06);
\draw[navy,line width=1.2pt] plot[domain=0:3.72,samples=141,variable=\x]
 (\x,{.69+4.85*(abs(cos(180*\x/3.72-90))+abs(sin(180*\x/3.72-90))-1)});
\foreach \xx/\labval in {0/{-\pi},.93/{-\pi/2},1.86/0,2.79/{\pi/2},3.72/{\pi}}{
 \draw[navy] (\xx,.56)--(\xx,.48) node[lab,below] {$\labval$};}
\foreach \posx/\col in {.93/rust,2.79/ocean}{
 \draw[\col,densely dotted] (\posx,.57)--(\posx,2.7);
 \fill[\col] (\posx,2.70) circle (2.6pt);}
\node[lab,anchor=east] at (.04,.72) {$3$};
\node[lab] at (1.86,2.99) {$2+\sqrt{2}$};
\node[lab,rotate=90] at (-.28,1.87) {Path score};
\node[lab] at (1.86,-.16) {$\Delta_i=\phi_i-\psi_i$};
\end{scope}
\begin{scope}[xshift=13.85cm]
\node[head] at (-.11,3.60) {(d) Edge score};
\node[lab] at (1.12,2.97) {Choices};
\node[lab] at (3.08,2.97) {Score};
\foreach \yy/\scoreval/\signval/\col in {2.22/0/-/rust,.99/1/+/ocean}{
 \draw[opp] (.39,\yy)--(1.95,\yy);
 \node[circle,fill=rust,text=white,minimum size=6mm] at (.39,\yy) {$-$};
 \node[circle,fill=\col,text=white,minimum size=6mm] at (1.95,\yy) {$\signval$};
 \node[text=navy] at (3.08,\yy) {$\scoreval$};}
\node[lab] at (1.63,-.16) {Opposite choices score one};
\end{scope}
\end{tikzpicture}}
\caption{\textit{From mode pairs to a graph partition.} (a) Vertical lines mark correlated pairs. Either horizontal coupling generates a correlation between the shaded modes $jA$ and $iB$. The two amplitudes interfere. (b) Each node denotes a pair source. Solid links favor equal phases, dashed links opposite phases. The two paths from $i$ to its reference $r_i$ favor different outcomes. (c) Optimizing the intermediate phases gives two equally good choices, $\Delta_i=\pm\pi/2$. (d) With aligned references, an edge scores one when its endpoints make opposite choices and zero otherwise.}\label{fig:pair}
\end{figure*}
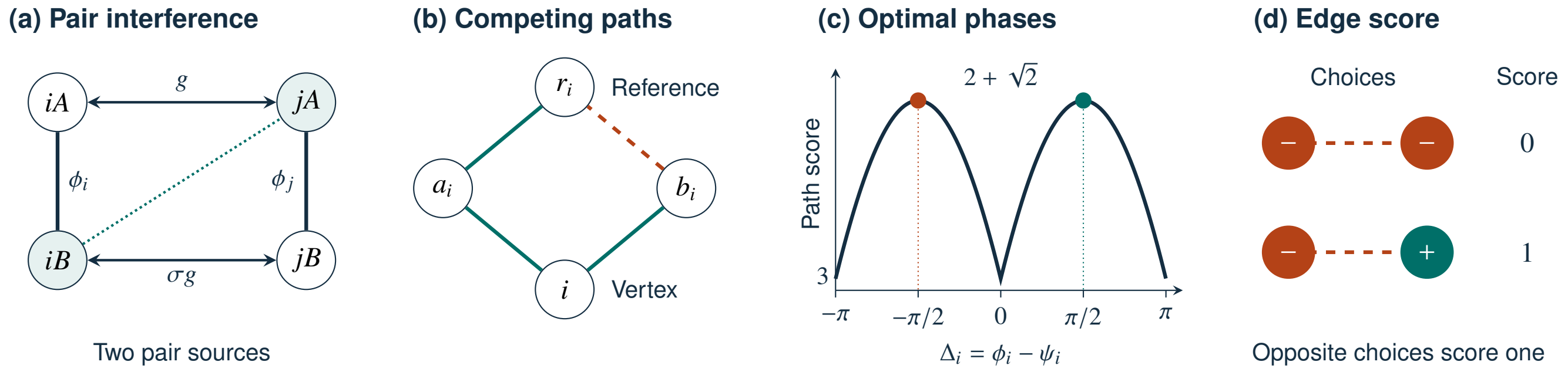

\emph{Main result.---}Fix a mean photon budget $N>0$ and a field transmission $0<\tau<1$. There exists $\xi>0$ such that computing an estimate $\widehat F$ satisfying
\begin{equation}
 |\widehat F-F_{\rm G}^\star|\le \xi F_{\rm G}^\star
 \label{eq:target}
\end{equation}
is NP-hard in the worst case as $m$ grows. The tolerance $\xi$ may depend on $N$ and $\tau$, but is independent of $m$. We fix rational $N,\tau$ and specify a bounded response $D$ by rational real and imaginary parts of polynomial bit length. The reduction extends to any fixed real, not necessarily rational, transmission and to distinct transmissions arbitrarily close to $\tau$~\cite{SM}.

\emph{A multimode Mach--Zehnder interferometer} realizes this response up to scale [Fig.~\ref{fig:device}(a)]. A splitter $S$ sends power fractions $1-p$ and $p$ through passive networks $B_0$ and $B_1$, respectively. Applying $\theta$ to the second arm and recombining with $S^\dagger$ gives
\begin{align}
 T_{\rm MZ}(\theta)&=(1-p)B_0+p e^{i\theta}B_1,\notag\\
 B_0&=(\tau I+iaD)/(1-p),\qquad B_1=-iaD/p .
 \label{eq:arms}
\end{align}
For $0<p<1-\tau$ and sufficiently small fixed $a>0$, both arms are contractions~\cite{Reck}. At calibration the $D$ terms cancel, giving $T_{\rm MZ}(0)=\tau I$. Only one arm acquires the phase, so $T_{\rm MZ}^\prime(0)=aD$. The common QFI factor $a^2$ preserves relative accuracy. Below we use the unscaled $D$ and choose it to construct instances which prove NP-hardness. For the physical device in Eq.~\eqref{eq:arms}, the collected power can depend on the incident mode to first order since $\partial_\theta(T_{\rm MZ}^\dagger T_{\rm MZ})|_0=a\tau(D+D^\dagger)$.  

\emph{Partial collection of complementary outputs.---} Suppose we collect all upper outputs and a fraction $\chi$ of the power in \emph{each} lower output [Fig.~\ref{fig:device}(a)]. For every fixed $0\le\chi<1$, computing the optimal QFI to sufficiently small fixed relative error remains NP-hard, even for uniform joint transmission at calibration~\cite{SM}. Because power gained by one output bank is lost by the other, recovery scales the total power slope by $1-\chi$; we adjust the couplings to account for the recovered light. At $\chi=1$ the phase can redistribute light but cannot change the total transmitted power. We will analyze that limit in a separate paper.

\emph{Pairwise contributions to the QFI.---} We now consider the upper outputs alone. For a pure Gaussian probe at $T=\tau I$, the basis that separates the input squeezers also separates the output covariance into single-mode blocks. The covariance part of the QFI then splits into single-mode and two-mode contributions~\cite{SM}.

Consider two modes with field transmissions $t_\pm(\theta)=\tau\pm\theta+O(\theta^2)$, so their field slopes are $+1$ and $-1$. A two-mode squeezed vacuum gives equal incident counts, with mean $N/2$ each. Since $\partial_\theta |t_\pm|^2|_0=\pm2\tau$, the detected means have slopes $\pm\tau N$. After independent losses their difference has variance $\eta\delta N$ and mean slope $2\tau N$. The squared slope divided by the variance is $4N/\delta$, saturating the quantum bound~\cite{Escher,Nair,SM}. The count difference cancels fluctuations in the number
of emitted pairs while adding the two transmission
signals. With several modes of each slope, any pairing
of opposite slopes attains the same sensitivity at
fixed total energy. Weak couplings lift this degeneracy
by allowing distinct pair sources to contribute to
the same output correlation.

\emph{Interference between pair correlations.---}
To determine how the relative phase affects sensitivity,
we consider a single link between two pair sources,
$i$ and $j$. Each prepares a two-mode squeezed vacuum in modes $A$ and $B$, with mean photon number $n$ per mode. The pair correlation of source $i$ is $\langle\hat a_{iA}\hat a_{iB}\rangle =\sqrt{n(n+1)}e^{i\phi_i}$. For a single link, the real symmetric response $D$ couples the $A$ modes with strength $g$ and the $B$ modes with strength $\sigma g$, where $\sigma=\pm1$. All other entries vanish [Fig.~\ref{fig:pair}(a)].

There are two ways to produce a correlation between $jA$ and $iB$. A photon from pair $i$ can move from $iA$ to $jA$, leaving its partner in $iB$. Alternatively, a photon from pair $j$ can move from $jB$ to $iB$, leaving its partner in $jA$. The derivative of the anomalous correlator for the output mode pair is
\begin{equation}
 \partial_\theta\langle\hat b_{jA}\hat b_{iB}\rangle=\tau g\sqrt{n(n+1)}\left(e^{i\phi_i}+\sigma e^{i\phi_j}\right).
 \label{eq:paths}
\end{equation}
The QFI is maximal when the two contributions in Eq.~\eqref{eq:paths} interfere destructively, leaving this output correlation unchanged to first order.

To see why, form the symmetric and antisymmetric superpositions of the two $A$ modes and, separately, of the two $B$ modes. These superpositions diagonalize the response. At cancellation, each photon is paired with a partner of opposite transmission slope. The count difference then attains the bound just derived. At constructive interference, both photons experience the same slope. The signal then competes with fluctuations in the number of emitted pairs.

The full interpolation is exact at any $n>0$. Define $f(n)=(\eta^2+\delta^2)n/[\delta(1+2\eta\delta n)]$. The four-mode QFI is
\begin{align}
 F_{ij}&=16g^2\left[f(n)+
 \left(\frac n\delta-f(n)\right)S_{ij}\right],
 \notag\\
 S_{ij}&=\frac{1-\sigma\cos(\phi_i-\phi_j)}2 .
 \label{eq:score}
\end{align}
At $50\%$ transmission with $n=g=1$, changing only the relative pair phase triples the QFI from $32/3$ to $32$.

For a network of equally bright pair sources with prescribed partners, the link contributions add. To establish this, divide the pair correlation matrix by $\sqrt{n(n+1)}$ to obtain a symmetric unitary $Z=UU^{\mathsf T}$. In the basis of the identical single-mode squeezers, decompose a Hermitian response as $U^\dagger D U=R+iA$, with $R$ real symmetric and $A$ real antisymmetric. In this basis complex conjugation preserves the state at calibration and reverses $A$. The QFI is quadratic in the response, so the cross term vanishes. Real rotations diagonalize $R$ or reduce $A$ to two-mode blocks. Each unit slope in $R$ gives the single-mode QFI $4f(n)$~\cite{Pinel}. Each antisymmetric block is equivalent to a pair with opposite slopes. Thus
\begin{equation}
 \frac{F_Q}{4}=f(n)\|R\|_{\rm F}^2+\frac n\delta\|A\|_{\rm F}^2 .
 \label{eq:squares}
\end{equation}
Here $\|\cdot\|_{\rm F}$ is the Frobenius norm. For one link, the four contributing entries of $DZ+ZD^{\mathsf T}$ have the same magnitude. Their squared norms sum to $4\|R\|_{\rm F}^2$, which yields Eq.~\eqref{eq:score}. Distinct links occupy disjoint entries in both $D$ and $DZ+ZD^{\mathsf T}$, even at a shared vertex. Since $\|A\|_{\rm F}^2=\|D\|_{\rm F}^2-\|R\|_{\rm F}^2$, their QFI contributions add. The contrast $n/\delta-f(n)=2\eta n(n+1)/(1+2\eta\delta n)$ is positive for every $0<\eta<1$.

\emph{Encoding Max-Cut in pair phases.---}Max-Cut asks for a division of the vertices of a graph into two sets that maximizes the number of edges crossing between them~\cite{Garey,Gap}. Represent each vertex by a pair source and each edge by the two couplings in Fig.~\ref{fig:pair}(a). An edge with $\sigma=+1$ scores one for opposite phases and zero for equal phases. Allowing continuous phases gives the rank-two relaxation of Max-Cut~\cite{RankTwo}, whose optimum can exceed the maximum cut. On a triangle, for instance, three phases separated by $2\pi/3$ score $9/4$, whereas the best cut has only two edges.

To select two phases, connect $i$ to a reference of phase $\psi_i$ by two paths [Fig.~\ref{fig:pair}(b)]. The path through $a_i$ favors equal phases on both links. The path through $b_i$ favors equal phases on one link and opposite phases on the other. Optimizing the phase at $a_i$ gives $1+|\cos(\Delta_i/2)|$ in units of the common link weight. At $b_i$ the sign reversal replaces the cosine by a sine. The two paths together score
\begin{equation}
 2+|\cos(\Delta_i/2)|+|\sin(\Delta_i/2)|,\qquad
 \Delta_i=\phi_i-\psi_i .
 \label{eq:binary}
\end{equation}
Its maxima are $\Delta_i=\pm\pi/2$ [Fig.~\ref{fig:pair}(c)], differing by precisely the phase $\pi$ favored by an original graph edge. Once the reference phases are aligned, every vertex faces the same binary choice of pair phase.

We use cubic graphs, in which every vertex has three
neighbors. Max-Cut remains NP-hard to approximate within
a sufficiently small fixed relative error on this
class~\cite{Gap,Report,Alimonti}. Connect neighboring references with links favoring equality. Choose squared coupling strengths $16$ on each path link, $4$ on each reference link, and $1$ on each graph edge. With these weights, aligning the references and moving each vertex to its nearer maximum cannot decrease the total score~\cite{SM}. Writing the choices as Ising spins $s_i=\pm1$, each original edge contributes $(1-s_i s_j)/2$, one unit exactly when the spins differ [Fig.~\ref{fig:pair}(d)]. For such a cubic graph on $p_g$ vertices, the optimal score exceeds $[16(2+\sqrt2)+6]p_g$ by exactly the size of its maximum cut.

\emph{Optimization over all Gaussian probes.---}Thus far we have prescribed which modes are paired and how bright they are. An unconstrained Gaussian source could instead place the photons on a few favorable links or squeeze entirely different combinations of modes. The main step is to construct a sensor for which neither choice removes the cut from the optimum. The construction must enforce three properties without
restricting the input state: opposite-slope pairing,
approximately uniform illumination of the graph, and
a common phase for all copies of each vertex.

A mixed Gaussian state is a mixture of displacements of a pure Gaussian state. Convexity of the QFI and its quadratic dependence on displacement at fixed covariance allow the same average energy to be spent on a single displacement in the most sensitive direction~\cite{SM}. For a pure probe write
\begin{equation}
 K=U\,\operatorname{diag}(\sqrt{x_j})\,U^{\mathsf T},\qquad X=KK^\dagger ,
 \label{eq:K}
\end{equation}
where $x_j$ are arbitrary squeezing occupations and $U$ is any passive transformation. Symmetry and the energy budget are the only constraints on $K$. The displacement may use up to $N-\operatorname{tr}X$ photons. The exact pair amplitudes have singular values $\sqrt{x_j(1+x_j)}$, so $K$ describes them to leading order for small $x_j$.

We start with two groups of opposite transmission slopes and add a small common slope. For paired photons the opposite slopes give the same information per photon at any brightness. The common slope rewards spreading the photons, since $f(n)/n$ decreases with brightness. A uniform estimate shows that any probe competitive with the distributed pairs must have small maximum occupation and small displacement. This justifies the low-occupation expansion at fixed total $N$~\cite{SM}.

Loss introduces a penalty that can be used to constrain the distribution of incident energy. For a Hermitian response $B$, the covariance contribution obeys
\begin{align}
 \frac{F_{\rm cov}}4
 &=
 \frac{\operatorname{tr}(XB^2)}{\delta}
 -\frac{\eta}{2}\|BK+KB^{\mathsf T}\|_{\rm F}^2-P
 \notag\\
 &\quad+
 O_{N,\eta}\!\left(
 \|B\|^2\operatorname{tr}X^2
 \right).
 \label{eq:cost}
\end{align}
The square penalizes the same two amplitudes as Eq.~\eqref{eq:paths}. The nonnegative term $P$ accounts for changes of the lost photon's mode that are invisible to the detector. Specifically, $\delta P$ is the squared norm of the projection of $\delta BK-\eta KB^{\mathsf T}$ onto matrices $KQ$ with $Q^\dagger=-Q$, using the real Frobenius inner product. It vanishes precisely when $K^\dagger K$ commutes with $B^{\mathsf T}$. In fact, the trace norm of this commutator is at most $2\|K\|_{\rm F}\sqrt{\delta P}/\eta$.

Small offsets in the slopes identify the intended partners. Only the matched offsets cancel in the square of Eq.~\eqref{eq:cost}. Couplings between copies of the same pair select a common phase. The copies can have unequal brightness, which keeps this preference for alignment even at high absorption~\cite{SM}. To test brightness across vertices, we include a response $C$ that mixes all labels with equal weight. On a matched set with amplitudes $z_i$, put $Y=\operatorname{diag}(|z_i|^2)$. Choose a real symmetric normalized Hadamard matrix for $C$. Multiplying the commutator on the right by $C$ gives
\begin{equation}
 ([Y,C]C)_{ii}=|z_i|^2-\frac1v\sum_{j=1}^v|z_j|^2 .
 \label{eq:balance}
\end{equation}
The trace norm of the commutator bounds the sum of the absolute brightness deviations. Thus concentrating energy on a few edges costs information elsewhere.

The full response combines transmission changes and phase couplings. An auxiliary bank of probe modes compensates for unwanted preferences for particular input energy distributions. These modes are themselves optimized, which changes the strength of the graph comparison while preserving its sign. Every competitive probe can then be replaced, with controlled loss of information, by one with the prescribed pairing and relative brightness~\cite{SM}. Only the pair phases remain free, and every assignment is realizable.

For a cubic graph $\mathcal G$ with $p_g$ vertices, let $v$ be the smallest power of two at least $4p_g$. A controlled clock distinguishes the $v$ labels by assigning them orthogonal phase patterns across $v+1$ copies, giving $O(p_g^2)$ modes. The quantum Margulis walk couples the copies of each label with a constant spectral gap, so the penalty per squared deviation from a common pair amplitude stays bounded away from zero as the graph grows~\cite{SM}. This yields
\begin{equation}
 \frac{F_{\rm G}^\star}{4N}
 =A_{p_g}+b\left[\frac{\operatorname{MaxCut}(\mathcal G)}{v}+\varepsilon_{\rm res}\right].
 \label{eq:gap}
\end{equation}
The baseline $A_{p_g}$ is efficiently computable. For any prescribed residual tolerance, we first choose the comparison strengths, fixing $b>0$ independently of graph size, and then take sufficiently large graphs to ensure that $|\varepsilon_{\rm res}|$ lies below that tolerance. Distinguishing two separated ranges of the maximum cut per vertex is NP-hard for cubic graphs~\cite{Gap,Report}. Since $v<8p_g$, the optima retain a fixed gap that Eq.~\eqref{eq:target} resolves for sufficiently small fixed $\xi$.

\emph{When few modes carry the phase.---}For $D\ne 0$, the stable rank $\rho=\|D\|_{\rm F}^2/\|D\|^2$ counts response modes weighted by their squared singular values relative to the largest. A phase acting once on $\ell$ modes gives $\rho\le\operatorname{rank}D\le\ell$.

At uniform transmission $T=\tau I$ with fixed $N,\tau$, bounded $\rho$ permits a polynomial-time algorithm for every fixed relative accuracy [Fig.~\ref{fig:device}(b)].

For a pure Gaussian probe, keeping the displacement and the $k$ largest squeezing occupations gives the bound
\begin{equation}
 \frac{|\Delta F_Q|}{4N\|D\|^2}
 \le C_{N,\eta}\left(\sqrt{\frac{\rho}{k+1}}+\frac{\rho}{k+1}\right).
 \label{eq:trunc}
\end{equation}
Each discarded occupation is at most $N/(k+1)$. Summing the two-mode terms and bounding the change in quadrature noise gives Eq.~\eqref{eq:trunc}~\cite{SM}. Since $4N\|D\|^2$ is the coherent optimum, this also bounds the error relative to $F_{\rm G}^\star$.

Truncating $D$ to rank $r_D$ costs at most $\|D\|\sqrt{\rho/(r_D+1)}$ in operator norm, controlling the error in $\sqrt{F_Q}$ by purification. A simultaneous rotation outside the retained input and output spaces preserves $T=\tau I$ and confines the probe to $2r_D+k+1$ modes. At fixed accuracy this dimension is constant, so real algebraic feasibility and bisection suffice.

\emph{Concluding remarks.---}Hard instances exist at every fixed loss, $0<\eta<1$. The coherent benchmark and a purification bound give
\begin{equation}
 4N\|D\|^2\le F_{\rm G}^\star\le\frac{4N\|D\|^2}{1-\eta}.
 \label{eq:bracket}
\end{equation}
Thus an efficiently computable coherent wavefront always attains at least a fraction $1-\eta$ of the optimum ($\ge 99\%$ at $99\%$ loss), and for any fixed $0<\epsilon<1$ hard instances exist where a pair source and two counters reach $1-\epsilon$ of the upper bound~\cite{SM}. While Eq.~\eqref{eq:score} gives a threefold single-link contrast, the full network's relative hardness gap $\xi$ can be much smaller yet stays independent of $m$. Gaussian probe design at fixed partial transmission therefore admits a constant-factor approximation but no polynomial-time approximation scheme unless $\mathrm{P}=\mathrm{NP}$, whereas bounded stable rank at uniform transmission restores one.
At the endpoints ($\eta=0$ or 1), one mode suffices: at extinction only the mean field changes to first order, and at unit transmission passivity requires $D=iH$ ($H$ Hermitian), with optimum $8N(N+1)\|H\|^2$~\cite{Matsubara,SM}. Even at partial transmission, placing the phase plate in Fig.~\ref{fig:device}(a) \emph{after} recombination gives $D=iT$ with maximal stable rank $\rho=m$, yet one displaced squeezed mode suffices~\cite{SM}. Placing the same plate inside one arm leaves the calibrated transfer unchanged while making the optimal QFI encode a maximum cut.

The NP-hardness and Max-Cut structure established in Eq.~\eqref{eq:gap} open new natural research avenues. 

First, does NP-hardness persist for arbitrary quantum probes when a mean photon budget allows arbitrarily bright pulses of vanishing probability, and how do constraints on photon-number fluctuations affect both ultimate sensitivity and optimization complexity? We will address optimization over arbitrary quantum states in a separate work.

Second, our construction suggests a quantum-optical simulation of Ising interactions: the two preferred mode-pair phases represent opposite spins, and the interaction energy of a prescribed spin configuration can be inferred from two-mode correlation responses [Eqs.~\eqref{eq:paths}, \eqref{eq:score}]. Efficient ground-state preparation would require an additional optimization mechanism.

Third, the same physical ingredients, squeezed light and multimode interference, underlie Gaussian boson sampling, whose probabilities are governed by the $\sharp$P-hard hafnian~\cite{HamiltonPRL2017,PRA2022,LAA2022}. Can the interference that encodes a hard optimization landscape in metrological sensitivity also be harnessed for quantum computational advantage through photon counting? How does the quantum complexity resource of Gaussian light associated with the $\sharp$P-hard hafnian~\cite{Oh2024,Entropy2026,AVSQS2026} manifest itself in quantum metrology? We will present an unexpected answer to the last question in a separate paper.

\paragraph*{Data availability.}
The results of this study are analytical.
The derivations are provided in the Letter and
the Supplemental Material.

\paragraph*{Conflicts of interest.}
The authors declare no competing financial or non-financial interests.

\paragraph*{AI Use Disclosure.}
The authors used Gemini Neon to assist with structural editing, clarity revisions, condensing text to meet length limits, and LaTeX formatting. All scientific concepts, mathematical proofs, and physical interpretations were conceived by the authors, who independently reviewed, verified, and edited all AI-assisted text for technical accuracy and completeness.

\end{document}


\title{Supplemental Material for\texorpdfstring{\\}{ }NP-Hardness of Choosing Optimal Gaussian Probe Light in Quantum Metrology}
\author{Kunwar Kalra}
\affiliation{Department of Mathematics, Texas A\&M University, College Station, Texas 77843, USA}
\author{Vitaly V. Kocharovsky}
\affiliation{Department of Physics and Astronomy, Texas A\&M University, College Station, Texas 77843, USA}
\maketitle
\setcounter{secnumdepth}{2}
\section{Statement and proof strategy}
Fix positive rational $N$ and rational $0<\tau<1$. Set $\eta=\tau^2$ and $\delta=1-\eta$. The main reduction uses a square nominal field transfer $T=\tau I$, a bounded derivative $D$ with rational real and imaginary parts, and polynomial input bit length. The input is one Gaussian state with mean photon number at most $N$. All prepared modes enter once. A phase reference and arbitrary joint measurements on the collected modes are allowed. There is no retained system or preparation record. Use the pointwise symmetric logarithmic derivative (SLD) convention for quantum Fisher information (QFI), including at changes of rank~\cite{BC,Rank}. The environment is in vacuum.

\textit{Theorem.} There exists $\xi=\xi(N,\tau)>0$ such that computing a two-sided relative approximation $|\widehat F-\FG|\le\xi\FG$ to the optimal QFI is NP-hard. The statement also holds with fixed algebraic $N,\tau$ in an algebraic input model. Section~\ref{sec:gap} explains the case of a fixed real calibration constant. One may additionally prescribe any fixed fractional shortfall $\varepsilon>0$ and require that a specified photon-pair source with two counters reach at least $1-\varepsilon$ of the unrestricted quantum upper bound, allowing $\xi$ to depend on $\varepsilon$.

We give a reduction from cubic Max-Cut. A common optical signal makes the optimal pair distribution diffuse. We show that three weaker comparisons select pair partners, equal magnitudes and finally phases. A second bank of input modes cancels unwanted directional preferences. We optimize over both banks. The comparison with the graph is made only after controlling the entire input. All constants below can depend on the fixed energy and transmission. None grows with the graph. Section~\ref{sec:gap} specifies the order of limits.

\textit{Notation relative to the Letter.} The graph has $p=p_g$ vertices. The pair phases of a vertex and its reference are $\phi_i=2\alpha_i$ and $\psi_i=2\beta_i$. The angles $\alpha_i,\beta_i$ are defined modulo $\pi$. We use $m$ for the size of one bank in the construction, so the complete device has $2m$ controllable probe modes. Each bank is split between the two arms. The ratio $r$ below compares pair amplitudes. In the Letter, $\varepsilon_{\rm res}$ denotes the error in Eq.~\eqref{eq:gap} divided by $8\gamma s^2w^2/\mathcal A$.

\section{Gaussian optimization and an expansion valid down to vacuum}
\sub{Gaussian probe parametrization}
Use $\F=F_Q/4$. Norms without subscripts are operator norms, $\|\cdot\|_1$ is the trace norm, and $\langle A,B\rangle=\tr(A^\dagger B)$. In grouped quadratures with vacuum covariance $I/2$, write $\rho(D)$ for the real representation with first block row $(\re D,-\im D)$, second $(\im D,\re D)$, and $\Omega=\rho(-\ii I)$. Set $A=\rho(T)$, $C_D=\rho(D)$. For input mean $d$ and covariance $W$ put
\[
 V=I/2+A(W-I/2)A^\T,\qquad X_D=C_D(W-I/2)A^\T+A(W-I/2)C_D^\T .
\]
Then $F_Q=\tfrac12\tr(X_DY_D)+d^\T C_D^\T V^{-1}C_Dd$ where $VY_DV+\Omega Y_D\Omega/4=X_D$~\cite{Monras,Nichols}. Solve on the range. At uniform strict loss every pure output factor is vacuum up to displacement in an appropriate passive basis. Indeed the kernel of $V+\ii\Omega/2$ is the intersection of those of $W+\ii\Omega/2$ and $(I+\ii\Omega)/2$. The vacuum--vacuum block of the tangent vanishes. The linear system on symmetric matrices has order quadratic in the mode count. Rational data admit polynomial bit cost by fraction-free elimination~\cite{Bareiss}.

Williamson decomposition realizes a mixed Gaussian as random translations of a pure one~\cite{Weedbrook}. Convexity of QFI at fixed mixing weights bounds it by the average QFI. The translated states have the same covariance contribution, and their mean contribution is a positive quadratic form. Concentrating the mean energy along a top eigenvector of that form matches or exceeds this upper bound. We may therefore use a pure displaced state and exhaust the budget. Encode its covariance by the complex symmetric matrix
\[
 K=U\diag(\sqrt{x_j})U^\T,\qquad X=KK^\dagger,\qquad Y=K^\dagger K=X^\T.
\]
Here $x_j$ are squeezing occupations and $U$ is passive. Every symmetric $K$ is allowed by Takagi factorization. In this convention the anomalous moment has singular values $\sqrt{x_j(1+x_j)}$. The displacement $\alpha$ costs $n_c=\|\alpha\|^2$ and $\tr X+n_c=N$. Since the narrowest input variance is at least $u_N/2$, $u_N=(\sqrt{1+N}-\sqrt N)^2$, the mean term in $\F$ is at most $n_c\|D\|^2/(\delta+\eta u_N)$.

\sub{Exact QFI and low-occupation expansion}\label{sec:weak}
For each fixed covariance write $\F_c(D)$ for the covariance contribution to $\F$. It is a quadratic form in $D$ over the reals. Define
\begin{align}
 \Phi_D(K)&=\frac\eta2\fr{DK+KD^\T}^2+
 \frac1\delta\min_{Q^\dagger=-Q}\fr{\delta DK-\eta KD^\T+KQ}^2,\label{eq:weak}\\
 E(D)&=\F_c(D)-\Phi_D(K),\qquad |E(D)|\le C_{N,\eta}\op D^2\tr X^2.\label{eq:error}
\end{align}
The second term describes the one-survivor part of a weak pair after projecting out rotations of the lost photon. We derive the expansion from the exact covariance solve to avoid any assumption about vacuum eigenvalues.

At $T=\tau I$, the same passive transformation separates the input squeezers and the calibrated output covariance into single-mode blocks. For each unordered mode pair $i,j$, the corresponding block of the SLD equation depends only on these two covariance blocks and the entries $D'_{ij},D'_{ji}$ of $D'=U^\dagger DU$. All pairs nevertheless depend on the same transformation $U$. First consider the real components $A_1=\re D'_{ji}$ and $B_1=\re D'_{ij}$. Put $a=\sqrt{x_i/(1+x_i)}$, $b=\sqrt{x_j/(1+x_j)}$, $q(a)=a/(1-a)$, $v(a)=1/2+\eta q(a)$. For $r_\pm=A_1q(\pm a)+B_1q(\pm b)$, let $M$ have diagonal $v(a)v(b),v(-a)v(-b)$ and both off-diagonal entries $-1/4$. The $qq,pp$ blocks give the exact unordered-pair contribution $\eta r^\T M^{-1}r/4$. Use zero when both modes are in vacuum. The imaginary components occupy disjoint $qp,pq$ blocks. Rephase mode $j$ by $\ii$ to use the same real rule, replacing $A_1,B_1$ by $\im D'_{ji},-\im D'_{ij}$ and $b$ by $-b$.

After clearing denominators the real formula has denominator
$\delta(1-a^2)(1-b^2)[a^2+b^2-2(\eta^2+\delta^2)a^2b^2]$ and homogeneous numerator degrees $4,6,8$. The leading ratio is
\[
 \eta(aA_1+bB_1)^2+
 \frac{[(\delta a^2-\eta ab)A_1+(\delta b^2-\eta ab)B_1]^2}{\delta(a^2+b^2)}.
\]
Replace $a,b$ by signed $\sqrt{x_i},\sqrt{x_j}$. This gives the leading quadratic form in Eq.~\eqref{eq:weak} by projecting the second square off the direction $(b,-a)$ in the real pair calculation. Under the squeeze-basis change the skew variable transforms by $Q\mapsto U^\T Q\bar U$. Since $a^2,b^2\le N/(1+N)$, \[  a^2+b^2-2(\eta^2+\delta^2)a^2b^2  \ge \frac{a^2+b^2}{1+N}. \] The full denominator is therefore bounded below by $\delta(a^2+b^2)/(1+N)^3$. The leading ratio is homogeneous of degree two with bounded gradient on the unit circle. These facts bound the error by $C(A_1^2+B_1^2)(x_i+x_j)^2$, including the substitution of square roots. A single mode gives $cx/(1+kx)$ and $2\eta x(1+x)/(1+kx)$ for real and imaginary unit slopes respectively, where
\[
 c=(\eta^2+\delta^2)/\delta,\qquad k=2\eta\delta .
\]
Their first-order terms also agree with Eq.~\eqref{eq:weak}. Summing via $(x_i+x_j)^2\le2(x_i^2+x_j^2)$ and bounded row and column norms proves Eq.~\eqref{eq:error}. The corresponding bilinear error uses the product of the two pair lengths by polarization. Its bound for derivatives $D,D^\prime$ is $C_{N,\eta}\op D\op{D^\prime}\tr X^2$.

\sub{Loss deficits for Hermitian responses}\label{sec:def}
For Hermitian $M$ define $\Delta(M)=\delta^{-1}\tr XM^2-\F_c(M)$. For a real symmetric unit pair its exact value is
\begin{equation}
 \frac{\eta(a+b)^2[a^2+b^2-2\eta ab-2\delta a^2b^2]}
 {\delta(1-a^2)(1-b^2)[a^2+b^2-2(\eta^2+\delta^2)a^2b^2]}.
 \label{eq:def}
\end{equation}
For an imaginary antisymmetric pair reverse the sign of $b$. The bracket in the numerator is $\eta(a-b)^2+\delta[a^2(1-b^2)+b^2(1-a^2)]$. A diagonal entry has unit deficit $2\eta x(1+x)/(1+kx)$. As the derivative of $y/\sqrt{1+y^2}$ on $[0,\sqrt N]$ lies between $(1+N)^{-3/2}$ and one, summation yields
\begin{equation}
 \Delta(M)\asymp\fr{MK+KM^\T}^2,\qquad
 |E(M)|\lesssim\op X\,\Delta(M).
 \label{eq:strong}
\end{equation}
Here and below the comparison constants are uniform in all matrix dimensions. For the second inequality divide each nonzero deficit by its leading ratio from Eq.~\eqref{eq:def} with $a,b$ replaced by signed square roots, the degree-four term in the bracket deleted and the denominator replaced by $\delta(x_i+x_j)$. The factor $(a+b)^2$ changes relatively by $O(\|X\|)$ even for differences, by the mean value theorem. The remaining leading bracket exceeds or equals $\delta(x_i+x_j)$, giving the same relative bound. Vanishing deficits coincide exactly. Diagonal terms follow directly. This relative estimate will protect the small penalty for concentrating photons.

\sub{Separating a projection penalty}
Put $D=B+\ii H$, with $B,H$ Hermitian. In Eq.~\eqref{eq:weak} shift $Q$ by $\ii(\eta-\ell)H^\T$ for a real $\ell$. Denote the quantity inside the second norm at this shift by $W_0$, and the squared real Frobenius projection of $W_0$ onto $\{KQ:Q^\dagger=-Q\}$ divided by $\delta$ by $P$.

The same definition applies at any skew shift. If $S=K^\dagger W_0-W_0^\dagger K$, then
\begin{equation}
 \|S\|_1\le 2\fr K\sqrt{\delta P},\qquad
 P=\frac1{2\delta}\sum_{x_i+x_j>0}\frac{|S'_{ij}|^2}{x_i+x_j}.
 \label{eq:proj}
\end{equation}
Indeed the orthogonal residual has Hermitian product with $K^\dagger$ on its left, and the projected part $KQ$ satisfies $\{Y,Q\}=S$. Solve in an eigenbasis of $Y$, denoted by primes, then use trace-norm Cauchy--Schwarz. In particular $P=0$ iff $S=0$. For the indicated shift,
\begin{align}
 S&=-\eta[Y,B^\T]+\ii(2\delta K^\dagger H K-\ell\{Y,H^\T\}),\label{eq:S}\\
 \Phi_D+P&=\tr X M(B,H)-\tfrac{\eta}{2}\fr{BK+KB^\T}^2+\beta\,\re\langle HK,KH^\T\rangle,\label{eq:unproj}\\
 M(B,H)&=B^2/\delta+(1+\ell^2/\delta)H^2+\ii(1+\eta\ell/\delta)[B,H],\qquad \beta=\eta-2\ell .\notag
\end{align}
In particular for $H=0$ we recover the loss identity of the Letter by taking $Q=0$ before projection. For clarity, putting $Z=\delta BK-\eta KB^\T$ gives $\fr Z^2=(\delta^2+\eta^2)\tr XB^2-2\eta\delta\,\re\langle BK,KB^\T\rangle$. Adding the first square of Eq.~\eqref{eq:weak} to $\fr Z^2/\delta$ gives $\tr XB^2/\delta-(\eta/2)\fr{BK+KB^\T}^2$. The general identities follow by expansion. In particular $\tr K^\dagger BK H^\T$ is real. Its imaginary cross term vanishes, while the commutator in $M$ remains.

\section{Comparisons between optical modes}
\sub{Weighted amplitude constraints at arbitrary transmission}
Fix
\[
 r=\eta/8,\qquad \ell=2\delta r/(1+r^2),\qquad \beta=\eta-2\ell>0.
\]
Suppose one wants two blocks of pair amplitudes related by a factor $r$. The identity
$r\fr U^2+r^{-1}\fr V^2-2\re\langle U,V\rangle=r^{-1}\fr{V-rU}^2$
implements this comparison using a linear energy term and an interference term. The same ratio cancels the phase contribution to Eq.~\eqref{eq:S} on the desired blocks. Equal weights give $\beta=3\eta-2$, changing sign in the high-absorption regime. We adjust the weights while keeping the nominal transmission identical in all ports.

\sub{Spectral separation of mode labels}

Start from a cubic graph on $p$ vertices. Use the smallest power of two $v\ge4p$ for the $4p$ phase variables defined below. Extra labels are unused in the graph comparison. Let $q=v+1$ be odd. Use a space $\mathcal V=\mathbb C^v\otimes\mathbb C^q$ and five unitaries $U_j$ on it.

For $j=1,\ldots,4$ take $I_v\otimes M_j$, with $M_j$ the four forward unitaries of the quantum Margulis walk (Gross and Eisert~\cite{Walk}, Observation 1). With adjoints included the average conjugation contracts traceless matrices in Frobenius norm by at most $5\sqrt{2}/8<1$. These matrices are explicit modular shifts, Fourier transforms and quadratic phases. For $j=5$ use the controlled clock
\[
 U_5|i,k\rangle=\exp(2\pi\ii i k/q)|i,k\rangle,\qquad 0\le i<v,\quad 0\le k<q .
\]
For every matrix $V$ on $\mathcal V$, with a size-independent constant,
\[
 \operatorname{dist}_{\rm F}(V,\{\operatorname{diag}(z)\otimes I_q\})^2
 \le C\sum_{j=1}^5\fr{[V,U_j]}^2.
\]
Apply the walk gap separately to the traceless parts of the $q\times q$ blocks of $V$ (the sum of squared commutators is the Dirichlet form times eight). This leaves $A\otimes I_q$. For it the fifth commutator has squared norm $2q\sum_{i\ne k}|A_{ik}|^2$ by character orthogonality. The discarded component costs at most twice its norm in this commutator. These estimates prove the claim.
\sub{Optical layout}
Use six left sectors $L_0,\ldots,L_5$ and ten right sectors $R_j,R'_j$ for $j=1,\ldots,5$. Each sector has a $+$ and a $-$ copy of $\mathcal V$, giving $m=32vq$. Define a Hermitian $H_0$ by five squares $L_0,R_j,L_j,R'_j,L_0$. In the $+$ group each left-to-right matrix block is identity except $(L_j,R'_j)$, where it is $U_j$. Use conjugate blocks in the $-$ group, include all adjoints, and set other entries to zero. Norms are bounded by the maximum degree.
 
Let $J$ equal $+I$ on $+$ and $-I$ on $-$. Let $A_0$ be diagonal with distinct sector labels $1,\ldots,16$ on $+$, their negatives on $-$. The kernel $\mathcal E$ of $K\mapsto A_0K+KA_0^\T$ on symmetric matrices consists of blocks
\[
 K_s=\begin{pmatrix}0&V_s\\V_s^\T&0\end{pmatrix}
\]
within each sector $s$. On $\mathcal E$ the weighted comparison above forces $V_L U=U V_R/r$ along each edge with block $U$. Three identity edges per square propagate $V_{L_0}$. The last edge tests the corresponding commutator. This estimate explains why the size of the label set can grow while the cost of violating these comparisons stays bounded below per squared distance.

Let $C$ act on $L_0+$ only as the real symmetric normalized Walsh--Hadamard on $v$ labels tensored with $I_q$. Let $G$ act only on $L_1+$ and $L_1-$ as $G_+,G_-$ defined below tensored with $I_q$. Fix a sufficiently small positive dyadic $u$ independently of size. Define
\[
 h=u^4,\qquad b=u^5,\qquad w=u^6,\qquad s=u^{32}.
\]
These scales separate the successive constraints:
\[
 \frac{w}{h}=u^2,\qquad
 \frac{w}{b}=u,\qquad
 \frac{h^4}{w^2}
 =\frac{\sqrt{s}}{w^2}=u^4.
\]
The first two ratios control deviations from the
prescribed amplitudes and brightness distribution.
The last two ensure that the remaining perturbative
errors are smaller than the graph contribution.
Let $A_r$ equal $r$ times the sector degree on the left and $1/r$ times the degree on the right, for both signs. Define
\[
 R_{\rm ph}(K)=\tr X A_r-\re\langle H_0K,KH_0^\T\rangle,\qquad
 \mathcal R_G(K)=\fr{GK+KG^\T}^2 .
\]

\sub{Stability of the amplitude constraints}
Denote the Frobenius projection onto $\E$ by $K_e$. There,
\[
 R_{\rm ph}(K_e)=\frac{2}{r}\sum_{(L,R)}\fr{U V_R-r V_L U}^2 .
\]
Indeed the two signs and both directed blocks give four real cross contributions per edge. The diagonal operator supplies $2r\fr{V_L}^2+2\fr{V_R}^2/r$. Let $\mathcal L$ consist of $V_L=\operatorname{diag}(z)\otimes I_q$ for every left sector, $V_R=r V_L$ on the right. Summing the finite paths and applying the commutator estimate gives $R_{\rm ph}(K_e)\ge c_1\operatorname{dist}_{\rm F}(K_e,\mathcal L)^2$, $c_1>0$. On bounded Frobenius balls $R_{\rm ph}$ is Lipschitz with a constant independent of size.

\sub{Graph-dependent contribution to the QFI}
Write $K_z$ for the element of $\mathcal L$ with label vector $z$. For equal moduli, $\tr X=N$ and no displacement, its reduced projection penalty $P$ vanishes for the first-bank slope defined below. Indeed $Y$ is scalar per sector, hence commutes with each transpose of the real comparison blocks. For $H_0$ each link has commuting label amplitudes, and $2\delta K_z^\dagger H_0K_z=\ell\{Y,H_0^\T\}$ follows from $2\delta r=\ell(1+r^2)$. This last identity holds for unequal moduli as well.

Let $\mathcal A=2(6+10r^2)$. The equal-modulus state has $z_i=e^{2\ii\alpha_i}\sqrt{N/(\mathcal A q v)}$. For a score link of weight $w_{ij}^2$ put $w_{ij}$ in $G_+$ and $\pm w_{ij}$ in $G_-$, symmetrically. We call opposite pair phases perpendicular and equal pair phases parallel, referring to the half angles $\alpha_i$. The plus sign favors the former and the minus sign the latter. On the $L_1$ sector the $+,-$ block of $GK_z+K_zG^\T$ is $(G_+\diag(z)+\diag(z)G_-^\T)\otimes I_q$. Counting the transposed blocks and the two orders of each pair gives
\[
 \mathcal R_G(K_z)=\frac{16 N}{\mathcal A v}
    \left(\sum_{ij}w_{ij}^2-S(\alpha)\right).
\]
Here $S$ sums $w_{ij}^2\sin^2(\alpha_i-\alpha_j)$ for plus links and $w_{ij}^2\cos^2(\alpha_i-\alpha_j)$ for minus links, each counted once. In the upper bound we apply this calculation only after the reduction to the paired subspace.
\sub{Reduction of continuous phases to Ising variables}
Let $G_{\rm in}$ denote the original simple cubic graph. For each original vertex $i$ add a reference $r_i$ and intermediates $a_i,b_i$. The links $ia_i,ib_i,r_i a_i$ are parallel and $r_i b_i$ is perpendicular, all magnitude 4. Each original edge is perpendicular, magnitude 1, and the corresponding reference edge is parallel, magnitude 2. Put $e=3p/2$ for the edge count. Total weight is $64p+5e$. The optimal score is
\[
 S^*=[16(2+\sqrt2)+6]p+\mc(G_{\rm in})=C_0 p+\mc(G_{\rm in}).
\]
Indeed for reference angle $\beta_i$ the two paths optimize to $16(2+|\cos(\alpha_i-\beta_i)|+|\sin(\alpha_i-\beta_i)|)$. Write $\alpha_i-\beta_i=\pm\pi/4+t_i$ modulo $\pi$ with $|t_i|\le\pi/4$. Align references and set tilts to zero. This gains $16\sqrt2\sum_i(1-\cos t_i)+4\sum_{ij}\sin^2(\beta_i-\beta_j)$. For an edge joining equal signs, the possible loss under rounding satisfies \[  \sin^2(\beta_i-\beta_j+t_i-t_j)  \le 3\sin^2(\beta_i-\beta_j)  +6\sum_{k\in\{i,j\}}(1-\cos t_k), \] by the sine addition formula and Cauchy--Schwarz. Opposite-sign edges cannot lose. Upon summation the tilt coefficient is at most $18<16\sqrt{2}$ and the alignment coefficient is $3<4$. Thus degree three suffices. The constant $6p$ comes from aligning the $3p/2$ reference edges.

\section{The response on both banks of probe modes}
The first bank carries the comparisons constructed in Sec.~III. We couple it to an equally large auxiliary bank whose input modes are also available for arbitrary Gaussian illumination.

\sub{Construction of the response matrix}

The coefficients below satisfy two cancellation
conditions. The forward coupling to the auxiliary
bank removes the leading dependence on the
distribution of incident energy. The reverse coupling
cancels the leading term linear in the interbank
amplitude $V$ for opposite-sign primary modes.
Section~V optimizes the remaining auxiliary amplitude
$F$.

Put $B=A_0+bC+wG$, $H=hH_0$. Both commute with $J$. For sufficiently small fixed $t>0$ choose
\begin{align*}
 D_0&=J+tI,\quad A=J/\delta+tcI,\quad \lambda_0=1/\delta+ct^2,\quad
 \alpha_0=\eta^2/\lambda_0,\quad
 \gamma=\eta+4\alpha_0(1/\delta^2-t^2c^2)>0,\\
 g_{jj}&=\frac{\eta(\delta d_{\rm opp}-\eta d_j)}
 {(\delta+\eta^2)d_j-\delta\eta d_{\rm opp}},\qquad d_j=(D_0)_{jj},\qquad d_{\rm opp}=2t-d_j .
\end{align*}
Here $g$ is diagonal, equals $-\eta I$ at $t=0$, and stays bounded. With $M$ from Eq.~\eqref{eq:unproj} let
\begin{align*}
 M_0&=M(B,H)-\eta B^2,\qquad R^\dagger R=L I-2AB+sT_1,\\
 T_1&=-M_0-\alpha_0(L^2I-4LAB)-\gamma B^2-\beta h^2 A_r+\gamma b^2 C^2 .
\end{align*}
Choose fixed $L>2\op{A}\sup_u\op{B}+1$ for the small $u$ under consideration. Take the positive square root for $R$. For $2m$ modes use
\[
 D_\Sigma=\begin{pmatrix}D_0+s(B+\ii H)&\sqrt{s}\,gR^\dagger\\
 \sqrt{s}\,R&0\end{pmatrix},\qquad
 K_\Sigma=\begin{pmatrix}K&V\\V^\T&F\end{pmatrix},\qquad X_\Sigma=K_\Sigma K_\Sigma^\dagger .
\]
$F$ is a symmetric amplitude block. Set $X=KK^\dagger$, $y=\fr V$, $f=\fr F$, $n=\tr X_\Sigma=N-n_c=\tr X+2y^2+f^2$, and let $a_0$ be the norm of same-sign entries of $K$. Throughout, constants are independent of $m,u$. Put $\lambda_s=\lambda_0+sL$.

\textbf{Order of limits.} Fix $N,\eta$, then $t$, then $L$, then a sufficiently small dyadic $u$. Only the graph size tends to infinity. This order allows the mean and covariance gaps derived below to become very small as $\eta\to0$ or $N\to\infty$.

\sub{Bounds on squeezing concentration and displacement}
For a fixed probe, $\sqrt{F_Q}$ is a seminorm of the derivative at fixed transfer. The purification in Sec.~\ref{sec:all} gives
\begin{equation}
 \left|\sqrt{F_Q(D)}-\sqrt{F_Q(D')}\right|\le 2\sqrt{N/\delta}\,\op{D-D'}.
 \label{eq:lip}
\end{equation}
The same bound holds for the optimized square roots. It will be important that this estimate applies at fixed $T$.

Let $Q_a$ project onto the second bank, $J_0=J\oplus0$, $z_a=\tr Q_aX_\Sigma=y^2+f^2$. In this section all covariance calculations use $K_\Sigma$. The positive quadratic form $\Delta$ in Eq.~\eqref{eq:strong} satisfies
\[
 \Delta(J_0)\asymp 4a_0^2+2y^2,\qquad \Delta(Q_a)\le z_a/\delta .
\]
The cross term $\F_c(J_0,Q_a)$ in the bilinear convention has absolute value at most $\sqrt{\Delta(J_0)z_a/\delta}$ because $J_0Q_a=0$. The diagonal squeeze-basis calculation yields
\[
 \F_c(I,M')=c\tr M'X_\Sigma(I+kX_\Sigma)^{-1},\qquad
 \Phi(I,M')=c\tr M'X_\Sigma
\]
for any Hermitian $M'$. In particular $\F_c(I,Q_a)=O(z_a)$. We need the sharper cancellation
\begin{equation}
 |\tr J_0X_\Sigma|\le a_0^2+y^2,\qquad
 |E(I,J_0)|\lesssim\op{X_\Sigma}(a_0^2+z_a).
 \label{eq:cross}
\end{equation}
The first follows by symmetry of opposite-sign pairs. For the second retain just the opposite-sign primary blocks $K_*$ of $K_\Sigma$ and let $Z=K_\Sigma-K_*$. Then $\fr Z^2=a_0^2+2y^2+f^2$. Write $X(v)=(K_*+vZ)(K_*+vZ)^\dagger$ and $g_1(X)=X^2(I+kX)^{-1}$. At $v=0$, $\tr J_0g_1(X(v))$ vanishes by equality of the two singular spectra. Its first derivative vanishes since $X'(0)$ has zero diagonal blocks on the two primary sign spaces. The extraction of $K_*$ is contractive in operator norm, so for $0\le v\le1$ one has
\[
 \op{X(v)}\le\op{X_\Sigma},\qquad \fr{X'(v)}\le2\sqrt{\op{X_\Sigma}}\fr Z,\qquad \|X''(v)\|_1=2\fr Z^2 .
\]
Differentiate $g_1$ twice using $(I+kX)^{-1}{}'=-k(I+kX)^{-1}X'(I+kX)^{-1}$. Terms with two $X'$ factors have trace norm $O_N(\fr{X'}^2)$, and terms with $X''$ have trace norm $O_N(\op X\|X''\|_1)$. Integration gives Eq.~\eqref{eq:cross} because $E(I,J_0)=-ck\tr J_0 g_1(X_\Sigma)$.

At $s=0$ the slope is $J_0+t(I-Q_a)$. Terms linear in $t$ cost $O(t(a_0^2+z_a))$ by Eq.~\eqref{eq:cross} and the cross bounds. Replacing the quadratic term by $t^2\F_c(I)$ costs $O(t^2 z_a)$. The common slope loses at least $ck\tr X_\Sigma^2/(1+kN)$ relative to $c\tr X_\Sigma$. For small $t$ the mean coefficient $(1+t)^2/(\delta+\eta u_N)$ is strictly less than $\lambda_0$. Thus, with $t$ sufficiently small and fixed,
\begin{equation}
 \lambda_0 N-\F|_{s=0}\gtrsim a_0^2+z_a+\tr X_\Sigma^2+n_c .
 \label{eq:loc}
\end{equation}
An equal-modulus $K_z$ with empty second bank costs $O(1/m)$ at $s=0$. Call any state that matches or beats this trial at the actual slope a competitor. By Eq.~\eqref{eq:lip} the $O(\sqrt s)$ perturbation implies $\op{X_\Sigma}=O((\sqrt{s}+1/m)^{1/2})$ for them.

\sub{Uniform control at finite occupation}
Equations~\eqref{eq:strong} and \eqref{eq:cross} now give
\[
 E(J_0+tI)\le-c_5t^2\tr X_\Sigma^2+O(\op{X_\Sigma}(a_0^2+z_a)),\qquad c_5>0 .
\]
The entrywise error in Sec.~\ref{sec:weak} gives $|E(Q_a)|\lesssim\op{X_\Sigma}z_a$ by summing squared projector rows in the squeeze basis. For a cross term with a bounded slope use Cauchy--Schwarz on the entrywise bounds to obtain $O((\tr X_\Sigma^2\,\op{X_\Sigma}z_a)^{1/2})$. Subtract $tQ_a$, absorb half the negative term, then use Eq.~\eqref{eq:error} and polarization for the $O(\sqrt s)$ change in slope. For sufficiently small $s$ this gives
\begin{equation}
 E(D_\Sigma)\le -c_6\tr X_\Sigma^2+O(\op{X_\Sigma}(a_0^2+z_a)),\qquad c_6>0 .
 \label{eq:cost}
\end{equation}
\section{Optimizing over the second bank}

Shift the skew variable in Eq.~\eqref{eq:weak} by
\[
 Q_0=\begin{pmatrix}\ii(\eta-\ell)sH^\T&\eta\sqrt s R^\T\\
 -\eta\sqrt s\,\overline R&0\end{pmatrix}.
\]
Write $W_\Sigma=\delta D_\Sigma K_\Sigma-\eta K_\Sigma D_\Sigma^\T+K_\Sigma Q_0$. Put $S_\Sigma=K_\Sigma^\dagger W_\Sigma-W_\Sigma^\dagger K_\Sigma$. Let $U$ be the unprojected sum of squares in Eq.~\eqref{eq:weak} at this shift. By Eq.~\eqref{eq:proj}, $\Phi_{D_\Sigma}=U-P_\Sigma$, $P_\Sigma\ge0$. Write $U_{\rm in}$ for the same unprojected expression on the first bank only with the top-left slope and shift.

\sub{The block expansion}
For clarity let $D_1=D_0+s(B+\ii H)$, $A_1=-\eta D_1^\T+\ii(\eta-\ell)sH^\T$ and $\rho_s=\sqrt{s}$. The four blocks of $W_\Sigma$ are
\begin{align*}
 W_{11}&=\delta D_1K+KA_1+\rho_s(\delta gR^\dagger V^\T-\eta V\bar R(I+g)),&
 W_{12}&=\delta D_1V+\rho_s\delta gR^\dagger F,\\
 W_{21}&=\rho_s\delta RK+V^\T A_1-\rho_s\eta F\bar R(I+g),&
 W_{22}&=\rho_s\delta RV .
\end{align*}
At $V=0$, multiplication gives
\begin{align*}
 U={}&U_{\rm in}+s\fr{RK}^2-2\eta s\,\re\langle RKR^\T,F\rangle\\
 &+s\left(\fr{gR^\dagger F}^2+\frac{\eta^2}{\delta}\fr{F\overline R(I+g)}^2\right).
\end{align*}
For example the two off-diagonal blocks of $W_\Sigma/\sqrt s$ are $\delta g R^\dagger F$ and $\delta RK-\eta F\overline R(I+g)$. The $g$-dependent part of the cross term cancels against the first square of Eq.~\eqref{eq:weak}.

Allowing $V$ adds
\[
 (1/\delta-\eta)\fr{D_0 V}^2+
 O\left(s y^2+\sqrt{s}\,fy+\sqrt{s}\,a_0 y+s^{3/2}y\right). 
\]
To check the delicate term, collect the coefficient of $2\sqrt s\,\re(\overline{K}_{ij}V_{ia}\overline R_{aj})$ with all $i,j$ ordered and $a$ in the added bank. The surviving-photon square gives $\eta[(d_i+d_j)g_{jj}+d_i]$. The second gives
\[
 g_{jj}(\delta d_j-\eta d_i)-
 \frac{\eta}{\delta}(1+g_{jj})(\delta d_i-\eta d_j)-\eta d_i .
\]
Their sum vanishes for opposite signs by the definition of $g$. For equal signs the remaining contraction costs $O(a_0 y)$ before multiplication by $\sqrt s$. Remaining terms follow by block parity and bounded operator norms. At $s=0$ the cost against $\lambda_0 n$ for $V$ is strictly positive because $2/\delta-(1/\delta-\eta)>0$ and $t$ is small.

	\sub{Preliminary bounds on competitive probes}
Expanding Eq.~\eqref{eq:unproj} on the first bank gives, with $Z_B=\re\langle BK,KB^\T\rangle$ and $Z_H$ defined in the same way,
\begin{align*}
 U_{\rm in}={}&\lambda_0\tr X+2tc\tr XJ-\tfrac\eta2\fr{JK+KJ^\T}^2+
 2s\tr XAB+O(s a_0^2)\\
 &+s^2[\tr X M_0-\eta Z_B+\beta Z_H].
\end{align*}
Only same-sign entries contribute to the $O(s a_0^2)$ cross term. The $2s\tr XAB$ term cancels against $s\fr{RK}^2-sL\tr X$ to first order. Since $|\tr XJ|\le a_0^2$, the leading cost on same signs stays positive for sufficiently small $t$.

Taking $s$ small and $m$ large, the last term of Eq.~\eqref{eq:cost} can be absorbed in the leading positive costs by Eq.~\eqref{eq:loc}. In the expansion in $V$ absorb the cross terms using those costs and $O(s^3)$ slack. Bound the term linear in $F$ by $\lambda_0 f^2/2+O(s^2)$. The mean gap persists by continuity of the norm bound. Thus
\[
 \lambda_s N-\F\ge P_\Sigma+c_7(a_0^2+y^2+f^2+n_c+\tr X_\Sigma^2)-O(s^2).
\]
For an equal-modulus trial with $V=F=0$, the upper diagonal block of $S_\Sigma$ vanishes by the phase and brightness conditions. The other diagonal block is zero. The off-diagonal block vanishes because $W_{12}=0$ and $F=V=0$. Thus the projection penalty vanishes and the deficit is $O(s^2+1/m)$. For $1/m\le s^2$, all quantities in parentheses are $O(s^2)$. In particular $\op{X_\Sigma}=O(s)$. Equation~\eqref{eq:cost} now costs at most $O(s^3)$ above zero. The four error terms in the expansion in $V$ are $O(s^{5/2})$ or smaller.

\sub{Completing the remaining square}
At order $s^2$ the optimizer can take advantage of
\[
 -\lambda_0 f^2-2\eta s\,\re\langle RKR^\T,F\rangle
 =-\lambda_0\fr{F-F_*}^2+\alpha_0s^2\fr{RKR^\T}^2,\qquad
 F_*=-\frac{\eta s}{\lambda_0}RKR^\T .
\]
This is a feasible symmetric amplitude. Contract $R^\dagger R$ twice. Since $AB$ preserves the signs, the two factors of $A$ on an opposite-sign entry multiply to $t^2 c^2-1/\delta^2$. Hence
\[
 \fr{RKR^\T}^2=L^2\tr X-4L\tr XAB+4(t^2c^2-1/\delta^2)Z_B+O(s+a_0^2).
\]
The $sT_1$ part of $R^\dagger R$ contributes separately to $s\fr{RK}^2$. Substitution gives
\begin{align}
 \lambda_s N-\F\ \ge{}& P_\Sigma+c_8(a_0^2+y^2+n_c)\notag\\
 &+s^2\left[\tfrac\gamma2\fr{BK+KB^\T}^2-\gamma b^2\tr XC^2+
 \beta h^2\,R_{\rm ph}(K)\right]-O(s^{5/2}),\label{eq:calibrated}\\
 R_{\rm ph}(K)={}&\tr X A_r-\re\langle H_0K,KH_0^\T\rangle.\notag
\end{align}
Here $c_8>0$. The extra bank changes the weight $\eta$ to $\gamma$ in the anticommutator. Its best response reinforces the desired pairing.

\sub{Construction of a matching lower bound}
Take the equal-modulus $K_z$ above, $V=0$, $F=F_*(K_z)$, and rescale the whole amplitude to norm $\sqrt N$. This rescales by $1+O(s^2)$ and preserves the completed square. Both $\op K$ and $\op F/s$ are $O(1/\sqrt m)$, so Eq.~\eqref{eq:error} costs $O(1/m)$. The only remaining issue is whether the skew projection spoils this trial.

For this trial the two diagonal blocks of $S_\Sigma$ vanish by the equal-modulus identity and $V=0$. Its off-diagonal blocks have Frobenius norm $O(s^{3/2}/\sqrt m)$ by the four blocks above. In Eq.~\eqref{eq:proj} use an eigenbasis respecting both banks. Each contributing denominator is at least a fixed multiple of $1/m$ because every singular value of $K_z$ is bounded below by a positive constant times $1/\sqrt m$. Thus $P_\Sigma=O(s^3)$. For this trial all terms discarded in Eq.~\eqref{eq:calibrated} cost only $O(s^3+1/m)$, including the common rescaling. Consequently the achieved deficit is
\begin{equation}
 \lambda_sN-\F=\tfrac{\gamma}{2}s^2w^2\mathcal R_G(K_z)+O(s^3+1/m).
 \label{eq:trial}
\end{equation}
\section{From an arbitrary Gaussian input to a cut}\label{sec:gap}
Put $a=\fr{K-K_e}$, $d=\dist(K_e,\mathcal L)$. The real blocks $C,G$ preserve signs and sectors. Thus $B$ in Eq.~\eqref{eq:calibrated} preserves the matched and unmatched supports under $K\mapsto BK+KB^\T$. On the unmatched support the least singular value is at least $1-O(b+w)$ by the distinct sector labels. On $\E$ the $b^2$ term cancels the subtraction exactly since $C$ acts on just one sign. Its cross term with $G$ vanishes since the supports are disjoint. Replacing $K$ by $K_e$ in the subtraction and in $R_{\rm ph}$ costs $O((b^2+h^2)a)$ inside the brackets. Completing a square against $a^2$ and applying the comparison bound on $\E$ gives
\begin{align*}
 \lambda_s N-\F\ge{}&P_\Sigma+c_9(a_0^2+y^2+n_c+s^2a^2+s^2h^2d^2)\\
 &+\tfrac\gamma2s^2 w^2\mathcal R_G(K_e)-O(s^2 h^4+s^{5/2}).
\end{align*}
Here $\sqrt{s}=h^4=u^{16}$. Taking $1/m\le s^2h^4$ and comparing an optimizer with Eq.~\eqref{eq:trial} gives $a=O(w)$, $d=O(w/h)$, $\sqrt{P_\Sigma}=O(sw)$. Equivalently one can use a sequence of competitors approaching the supremum.

\sub{Equal brightness from a lost-photon comparison}
Compress $S_\Sigma$ to $L_0+$ of the first bank. Compared with Eq.~\eqref{eq:S} for $K$ alone, the additional contributions have trace norm $O(\sqrt s\,y+y^2)=O(s^{3/2})$. Indeed the top-left block of $W_\Sigma$ changes by $O(\sqrt s\,y)$ in Frobenius norm and the lower-left block has norm $O(\sqrt s+y)$. The commutator inside this compression is $sb[Y_{00},C_{00}]$, with $00$ denoting the indicated block. The phase term vanishes at the nearest $K_z\in\mathcal L$ and changes by $O(sh\,w/h)=O(sw)$ in trace norm by Frobenius Cauchy--Schwarz. The trace bound in Eq.~\eqref{eq:proj} and $\sqrt s=O(w)$ therefore give
\[
 Y_z=\diag(|z|^2)\otimes I_q,\qquad
 \|[Y_z,C_{00}]\|_1=O(w/b+w/h)=O(u),
\]
since replacing $Y_{00}$ costs $O(w/h)$ in trace norm. Multiply the commutator on the right by $C_{00}$, then retain the diagonal. This cannot increase trace norm. As $C_{00}^2=I$ and the squared Hadamard entries are $1/v$, we obtain
\[
 q\sum_i\left||z_i|^2-\frac1v\sum_j|z_j|^2\right|
 =\left\|\diag\big([Y_z,C_{00}]C_{00}\big)\right\|_1=O(u).
\]
Replace all moduli by their common root mean square. Since $(\sqrt x-\sqrt y)^2\le|x-y|$, this costs $O(\sqrt u)$ in Frobenius norm. Restoring energy $N$ stays within that error because $n_c+2y^2+f^2=O(s^2)$.

\sub{Approximation gap and input bit complexity}
The graph quadratic form has a dimension-independent Lipschitz constant on bounded Frobenius balls. Combining the rounded upper bound with the matching trial state in Eq.~\eqref{eq:trial} gives
\begin{equation}
\frac{\FG}{4N}=\lambda_s-\frac{8\gamma s^2w^2}{\mathcal A v}
 (64p+5e-C_0p-\mc(G_{\rm in}))+O(s^2w^2\sqrt u)+O(1/m).
 \label{eq:gap}
\end{equation}
The reduction requires only a fixed positive
approximation gap for cubic Max-Cut~\cite{Alimonti}. Berman and Karpinski~\cite{Gap,Report} give NP-hard cubic instances with $p=224n$ and maximum cut at most $(331+\epsilon)n$ or at least $(332-\epsilon)n$ for fixed small $\epsilon>0$. Since $4p\le v<8p$, the two promised ranges of $\mc(G_{\rm in})/v$ are separated by at least \[  \frac{(1-2\epsilon)n}{8p}  =\frac{1-2\epsilon}{1792}. \] The separation in Eq.~\eqref{eq:gap}, after division by $s^2w^2$, is therefore bounded below by a positive constant before accounting for the residual errors. First fix $N,\eta$, then $t$ and $L$, then take a sufficiently small fixed dyadic $u$ so the uniform $O(\sqrt u)$ error consumes less than one eighth of this separation. Next take $m$ large. The midpoint distinguishes the two cases with some fixed positive two-sided relative tolerance because the optimum has a size-independent upper bound. The factor $s^2w^2=u^{76}$ is small but fixed. The constants may be hard-coded and finitely many small sizes handled directly. No numerical tolerance is claimed.

The graph and walks are explicit. The clock and walk entries use roots of unity with polynomial-time approximations. The spectrum of $R^\dagger R$ lies in a fixed compact subinterval of $(0,\infty)$, so the square root may be evaluated by a geometrically convergent binomial series after constant rescaling. Polynomial-bit rational arithmetic with guard digits gives entrywise error $O(m^{-3})$ and hence operator error $O(m^{-2})$. Equation~\eqref{eq:lip} absorbs it into the size error. Midpoints are computable to the same precision. The rational derivative is physically admissible on a two-sided neighborhood because $\tau<1$.

\textit{Fixed real calibration.} The estimates also hold for fixed real $\tau$ with only $D$ as input. Once the dyadic strengths are fixed, approximate the scalar coefficients by hard-coded rationals to sufficiently small \emph{constant} error. The matrices they multiply, including $A_r$ at fixed $\eta$, have bounded operator norm. The positive square root is operator Lipschitz on a uniformly positive interval by the Sylvester equation for the difference of two square roots. Equation~\eqref{eq:lip} therefore absorbs this error. The threshold coefficients can be rounded similarly. Each calibration has its own reduction and requires no oracle for a varying transmission.
\sub{Stability under perturbations of both matrices}
A neighborhood of radius independent of the mode count preserves the decision threshold if we reserve part of the promise gap. This includes a family with distinct transmissions.

\textit{Postprocessing bounds.} Let $\|T'-\tau I\|\le\varepsilon$, $\|D'-D\|\le\varepsilon$ with $0<\varepsilon<\min(\tau,1-\tau)/2$. Set $\tau_\pm=\tau\pm\varepsilon$. For a fixed input, write $\F(T,D)$ as before. The two contractions $\tau_- (T')^{-1}$ and $T'/\tau_+$ can each be implemented by adding vacuum at the output. Monotonicity gives
\[
 \F(\tau_- I,\tau_-(T')^{-1}D')\ \le\ \F(T',D')\quad
 \le\ \F(\tau_+ I,\tau_+(T')^{-1}D') .
\]
Both modified slopes differ from $D$ by $O(\varepsilon)$ at bounded $\op D$, independently of dimension. The purification bound in Sec.~\ref{sec:all} and triangle inequality therefore allow us to replace them by $D$ with $O(N\varepsilon)$ error in information.

\textit{Changing only the common loss.} For pure displaced probes with mean at most $N$, the derivative of the mean contribution with respect to $\tau$ is bounded by a constant times $N\op D^2$ on the indicated compact interior interval. Indeed the nominal quadrature variances have a uniform positive lower bound and their derivatives are bounded at fixed $N$. The covariance derivative obeys the same bound, with a constant allowed to depend on $N,\tau$. To see this use the pair formula in Sec.~\ref{sec:weak}. Differentiating the rational expression with respect to transmission leaves the numerator and its derivative of order $(a^2+b^2)^2$ times squared slope entries. The denominator is bounded below by a constant times $a^2+b^2$ and its derivative is $O(a^2+b^2)$. Thus each pair costs at most a constant times $(x_i+x_j)$ times squared entries. Both vacua give zero. Sum by rows and columns, using the explicit diagonal formula as well.

Consequently $|\FG(T',D')-\FG(\tau I,D)|\le C_{N,\tau} N\varepsilon$ for bounded slopes. Take a supremum after the two inequalities. A fixed small positive $\varepsilon$ suffices for the constant promise separation in Eq.~\eqref{eq:gap}. The reduction to pure displaced inputs holds at either transfer.

\textit{A concrete nonuniform family.} Set $T'_{ii}=\tau+\varepsilon i/(2m)$ on $2m$ modes for sufficiently small rational $\varepsilon$. All singular values are distinct. Fixed changes of input and output basis preserve the result. The proof establishes existence without specifying the tolerance.

\section{A single internal phase and an efficient regime}

\sub{Constructing the interferometer}
Start with any strict contraction $T$ and bounded slope $D$. Take a fixed $0<p<1-\op T$ and $a>0$ with $a\op D\le\min(p,1-p-\op T)$. Put the following contractions in the two arms
\[
 B_0=\frac{T+\ii aD}{1-p},\qquad B_1=\frac{-\ii aD}{p}.
\]
For probe and vacuum inputs use $S=\left(\begin{smallmatrix}\sqrt{1-p}\,I&-\sqrt p\,I\\ \sqrt p\,I&\sqrt{1-p}\,I\end{smallmatrix}\right)$. Here $p$ is the splitter power fraction. Applying the inverse splitter and collecting only the original ports gives
\[
 T(\theta)=(1-p) B_0+p e^{\ii\theta} B_1,\qquad T(0)=T,\qquad \dot T(0)=aD.
\]
Realize each contraction by its singular vectors, beam splitters and vacuum. All phases in the second arm respond with the same sign and strength. At fixed $T=\tau I$ and bounded slopes in our construction, $p,a$ can be positive rational constants independent of the graph. Only the fixed transfer matrices need specification. Information rescales by $a^2$, leaving relative hardness unchanged. A scalar phase on a multimode arm can change both the power collected and the output mode pattern through interference.

\sub{A constructive approximation at bounded stable rank}
\textbf{Proposition.} Fix rational $N,\tau$ as before. At $T=\tau I$, let $D\ne0$ have stable rank $\rho=\fr D^2/\op D^2$. For every fixed $\epsilon>0$ and $\rho_0<\infty$, there is an algorithm polynomial in the input length that approximates the optimal QFI to relative error at most $\epsilon$ whenever $\rho\le\rho_0$. A single internal phase acting once on $\ell$ modes has $D=\ii A\Pi_\ell B$ for fixed matrices and a rank-$\ell$ projector $\Pi_\ell$. Thus $\rho\le\ell$ regardless of the number of other modes.

\textit{Truncate weak squeezers.} Normalize $\op D=1$. In the squeeze basis discard all but the largest $k$ occupations, retaining the displacement. Each discarded $x_j\le N/(k+1)$. Put $t_i=\sqrt{x_i}$. For an unordered pair let $b_{ij}=|D'_{ij}|^2+|D'_{ji}|^2$ in this basis. On the bounded occupation range the pair contribution in Sec.~\ref{sec:weak} has gradient in $(t_i,t_j)$ of norm at most $C_{N,\eta} b_{ij}(t_i+t_j)$. Indeed the transformed numerator is of order four at zero with first derivatives of order three, and the denominator is bounded below by a multiple of $t_i^2+t_j^2$ with first derivatives of order one. The signs for imaginary entries leave this bound intact. This gives a continuous derivative even at the origin. The diagonal bound follows directly.

Putting $t_j$ to zero costs at most $C b_{ij}(t_i t_j+t_j^2)$. Sum with $j$ in the tail. By row and column norms $\sum b_{ij} t_i^2\le 2N$ and $\sum_{j\ {\rm discarded},i} b_{ij}t_j^2\le 2\rho N/(k+1)$. Cauchy--Schwarz bounds the mixed sum. The mean part changes by $O_{N,\eta}(N/\sqrt{k+1})$ since the inverse variance in each discarded quadrature is Lipschitz in $t_j$. Thus the normalized QFI loss is at most
\[
 \frac{|\Delta F_Q|}{4N}\le C_{N,\eta}
 \left(\sqrt{\frac{\rho}{k+1}}+\frac{\rho}{k+1}\right).
\]
All constants here are effective, for instance by bounding polynomial coefficients on the compact interval or solving the fixed-variable scalar inequalities over the reals. The coherent floor of one converts this to relative precision.

\textit{Compress the mode space.} For exact rank $r_D$, the span of the ranges of $D$ and $D^\dagger$ has dimension at most $2r_D$. A simultaneous unitary on the orthogonal complement preserves $D$ and $T$. Rotate the remaining $k$ squeeze vectors and displacement so they are supported in the first $k+1$ extra coordinates together with this span. The rest is vacuum. Optimization on at most $2r_D+k+1$ modes is now of fixed dimension. Use real algebraic feasibility and bisection on the pair formulas, retaining exact zeros. For bounded stable rank, first truncate $D$ to $O_{\eta}(\rho/\epsilon^2)$ singular values. The omitted operator norm is $O(\epsilon\sqrt\delta)$ with a suitable constant. Equation~\eqref{eq:lip} controls the error in the square root. Use fixed fractions of $\epsilon$ for the two truncations and for the final solve. Polynomial-bit approximations to orthonormal bases suffice by the same continuity bound. Taking $k=O_{N,\eta}(\rho/\epsilon^2)$ completes the argument. The cost can grow rapidly with the fixed parameters.

For clarity, compression can use rational spanning vectors for the retained response subspaces, rounded at polynomial precision, with an orthonormalization of only a constant number of columns. Equivalently a polynomial-time approximate singular value decomposition in backward error gives the same conclusion. The compressed optimization uses only a fixed number of real variables, including the orthonormality constraints. Standard fixed-dimensional real quantifier elimination applies~\cite{Renegar}. An exactly zero response is trivial. This algorithm applies at fixed accuracy, energy and transmission. It does not classify all unbounded-rank families.

\sub{Near-optimality of differential photon counting}

In the first bank choose any two ports of opposite sign. Feed them a two-mode squeezed vacuum containing $x=N/2$ photons per mode. The joint number distribution before loss has counts $(n,n)$ with $\mathbb E n=x$. At uniform power transmission $\eta$, conditional on $n$ the two detected counts are independent binomial thinnings. Their difference $Y$ has mean zero and
\[
 \operatorname{Var}Y=2\eta\delta x .
\]
For the bare response $J$ the mean derivative is $4\tau x$. The ratio of squared mean slope to variance gives a lower bound $8x/\delta$ on classical information, saturating $4N/\delta$. This is the physical reason for starting with opposite transmission slopes when the sample absorbs almost all the light.

The common slope $tI$ cancels in the count difference. For the full $D_\Sigma$, the derivative changes by $O(sx)$ since the normal density is diagonal on the two occupied ports. Off-diagonal couplings contribute no first derivative to these two means. The nominal variance is unchanged. Meanwhile $\op{D_\Sigma}\le 1+t+O(\sqrt s)$, and the unrestricted purification ceiling is $4N\op{D_\Sigma}^2/\delta$. 

The fraction therefore approaches one as $t$ and then $s$ decrease. Choose $t$ small enough for both Eq.~\eqref{eq:loc} and this target, then $u$ small enough for the target and the cubic gap, then the size sufficiently large for rounding. Both the fixed gain and the hardness conclusion follow. The order of the quantifiers is essential.

\sub{Single-mode optima}
At $T=0$ the output covariance tangent vanishes, leaving only coherent displacement, which achieves $4N\op D^2$. The same conclusion follows from the purification bound for arbitrary probes. At $T=I$ a differentiable two-sided contraction family satisfies $D+D^\dagger=0$. The first-order change for every finite-energy Gaussian probe is the passive unitary tangent with generator $H=-\ii D$. This follows directly from the first two moments, which fix the Gaussian state derivative. The lossless result~\cite{Matsubara} gives $8N(N+1)\op H^2$, attained by squeezing an eigenmode of greatest absolute eigenvalue. This is a pointwise statement. Quadratic loss at an endpoint can affect a neighboring limit of information~\cite{Rank}.

\textit{A common output phase.} For $D=\ii T=\ii\tau I$ with $0<\tau<1$, any squeeze basis preserves the response. By Sec.~\ref{sec:weak}, the covariance contribution to $\F$ per squeezed photon, $2\eta^2(1+x_j)/(1+2\eta\delta x_j)$, increases with occupation $x_j$. Concentrating $x=\sum_j x_j$ photons of squeezing in one mode also minimizes its output noise. Aligning the displacement derivative with that quadrature attains the mean bound $\eta(N-x)/[\delta+\eta(\sqrt{1+x}-\sqrt x)^2]$. Only $x\in[0,N]$ remains to be optimized.

\section{Purification bound for the optical response}\label{sec:all}
\newcommand{\nn}{\hat n}

For a smooth strictly lossy passive channel with a possibly rectangular $T$, write $\Lambda=I-TT^\dagger=LL^\dagger$ in the notation of the Letter and $\lambda=\|\Lambda^{-1/2}D\|$. We write $\nn$ for total incident photon number. At mean photon budget $N$ the purification bound gives $F_Q\le4N\lambda^2$~\cite{Escher,Nair}. We include the argument since it also gives the continuity estimate used above.

Take $C=I-T^\dagger T$. A one-photon isometry and its derivative may be chosen as
\[
 V=\begin{bmatrix}T\\ C^{1/2}\end{bmatrix},\qquad
 \dot V=\begin{bmatrix}D\\-C^{-1/2}T^\dagger D\end{bmatrix}.
\]
Indeed $V^\dagger\dot V=0$. Subtract the derivative of $C^{1/2}$ from the lower derivative above and multiply on the right by $C^{-1/2}$. The result is anti-Hermitian by differentiation of $V^\dagger V=I$, so the difference can be implemented by an infinitesimal environment rotation. Write $\mathcal V$ for the passive lift to Fock space. For every input vector $\psi$, including purification registers,
\[
 \|\dot{\mathcal V}\psi\|\le\lambda\|\sqrt{\nn}\psi\|.
\]
On each photon-number sector different differentiated slots are orthogonal. The sum of same-slot terms is the one-body lift of $\dot V^\dagger\dot V=D^\dagger \Lambda^{-1}D$. The limit for finite mean follows from $V^\dagger V(\theta)=I+O(\theta^2)$ and telescoping the tensor powers, which bounds the squared difference quotient by a constant times the photon number. Monotonicity under discarding ports gives $F_Q\le 4N\lambda^2$.

\section{Collecting a fixed fraction of every complementary output}\label{sec:collection} \textbf{Proposition.} In Fig.~1(a), collect all upper outputs and a power fraction $\chi$ of each lower output, allowing an arbitrary joint measurement. The internal loss ports remain inaccessible. For each fixed $0\le\chi<1$, fixed rational budget $N>0$ and upper field transmission $0<\tau<1$, the fixed-relative-error hardness result holds with $T_{\rm MZ}(0)=\tau I$. The arm design and accuracy can depend on these constants. Alternatively one may prescribe exactly uniform \emph{joint} transmission at calibration. The first construction fixes the transfer to the upper output bank. The second fixes the joint power transmission of both collected banks. These conditions need not hold simultaneously. We use the fixed-constant input convention of Sec.~\ref{sec:gap} and give rational constructions below.  \sub{Separating power changes from rotations into vacuum} For a full-column-rank calibrated transfer $M=VP$ in polar form, $V^\dagger V=I$ and $P>0$. Denote the derivative by $J_M$, and let $\Gamma_{ij}=\langle\hat a_j^\dagger\hat a_i\rangle$ include the displacement. For a fixed probe, in units of $F_Q/4$, \begin{equation}  \F(M,J_M)=\F(P,V^\dagger J_M)  +\tr\Gamma J_M^\dagger(I-VV^\dagger)J_M .  \label{eq:normal} \end{equation} Indeed a fixed output rotation gives calibrated blocks $[P\,;\,0]$ and derivative blocks $[V^\dagger J_M\,;\,E]$ stacked vertically. The second block is vacuum. Realize its derivative by coupling the first block into it with generator block $EP^{-1}$. In the spectral SLD formula the first tangent stays in the vacuum sector of the second block. The other connects that sector to the one-photon sector, so the cross term vanishes. The latter contribution is the squared coupling averaged over the first block, $\tr[(P\Gamma P)(EP^{-1})^\dagger EP^{-1}]=\tr(\Gamma E^\dagger E)$. This argument uses only the local channel and applies also to displaced and mixed probes.  In the splitter convention of Sec.~VII let $p$ denote the splitter fraction, $c_p=\sqrt{p/(1-p)}$, and put \[  u=(1,-\sqrt\chi\,c_p)^\T,\quad v=(1,\sqrt\chi/c_p)^\T,\quad  M_\chi(\theta)=u\otimes(1-p)B_0+v\otimes p e^{\ii\theta}B_1 . \] A real rotation sends $u$ to $(d,0)^\T$ and $v$ to $(j,j\sqrt\mu)^\T$, where \[  d=\|u\|,\qquad j=(1-\chi)/d,\qquad  \mu=\frac{\chi}{p(1-p)(1-\chi)^2}. \] The cross term in collected power is proportional to $u^\T v=1-\chi$. In fact, writing $U=T_{\rm MZ}$ for the upper transfer, we have \[  M_\chi^\dagger M_\chi=(1-\chi)U^\dagger U+\chi M_1^\dagger M_1,\qquad  \partial_\theta(M_\chi^\dagger M_\chi)=(1-\chi)\partial_\theta(U^\dagger U). \] Here $M_1^\dagger M_1$ is phase independent. This power identity alone does not control the QFI of the joint measurement.  Use the arms of Eq.~(3) of the Letter with $p<1-\tau$ fixed. In these coordinates \[  M_\chi(0)=  \begin{bmatrix}\sigma I+\ii a(d-j)D\\-\ii a j\sqrt\mu D\end{bmatrix},  \qquad \frac{\dot M_\chi(0)}{aj}=\begin{bmatrix}D\\\sqrt\mu D\end{bmatrix},  \qquad \sigma=d\tau<1 . \] As $a$ decreases, $P=\sigma I+O(a)$ and $V=[I\,;\,0]+O(a)$ in operator norm uniformly in dimension, since $P=(M_\chi^\dagger M_\chi)^{1/2}$ stays uniformly invertible. Equation~\eqref{eq:normal} and the fixed-probe estimates of Sec.~\ref{sec:gap} give, uniformly for pure displaced probes, \begin{equation}  \frac{F_Q}{4a^2j^2}=\F(\sigma I,D)+\mu\tr\Gamma D^\dagger D+O(a).  \label{eq:weighted} \end{equation} Indeed $V^\dagger\dot M_\chi/(aj)=D+O(a)$ and the normalized orthogonal Gram matrix is $\mu D^\dagger D+O(a)$. The second term can be large. We next show how to include it in the reduction. Only after fixing the resulting gap do we choose the small positive constant $a$.  \sub{A reduction with an arbitrary fixed weight on the photon density} Let $\F_\mu=\F(\sigma I,D)+\mu\tr\Gamma D^\dagger D$ for any fixed finite $\mu\ge0$. Use Secs.~II--VI with $\eta=\sigma^2$, $\delta=1-\eta$, and their original notation. The added term is linear in the state. The pure displaced reduction still applies, with $\Gamma=X_\Sigma+\alpha\alpha^\dagger$. For the centered part it adds exactly $\mu\fr{D_\Sigma K_\Sigma}^2$ to the unprojected expression $U$. The projection penalty $P_\Sigma$ and the finite-occupation error $E$ are unchanged as functions of the response.  Put $l=1+\mu$, $a_1=1/\delta+\mu$, $c_1=c+\mu$, $Q=B+\ii H$. In Sec.~IV replace the following coefficients, keeping $D_0=J+tI$ and $d_j,d_{\rm opp}$ as defined in that section. \begin{align*}  A&=a_1J+tc_1I,\qquad \lambda_0=a_1+c_1t^2,\qquad  \alpha_0=\frac{\eta^2}{\lambda_0 l^2},\qquad  \gamma=\eta+4\alpha_0(a_1^2-t^2c_1^2),\\  g_{jj}&=\frac{\eta(\delta d_{\rm opp}-\eta d_j)}  {(\delta l+\eta^2)d_j-\delta\eta d_{\rm opp}},\qquad  M_0=M(B,H)-\eta B^2+\mu Q^\dagger Q,\qquad  l R^\dagger R=L I-2AB+sT_1 . \end{align*} Use the same expression for $T_1$ with these coefficients and take $L>2\|A\|\sup_u\|B\|+1$. At $t=0$, $g=-\eta I/(1+\delta\mu)$. Thus $g$ remains bounded, $\gamma>0$, and $R^\dagger R$ has a fixed positive lower bound for small $t,s$. All comparisons in Sec.~III are retained.  \textit{Localization.} At $s=0$ the extra centered term is $\mu[(1+t^2)\tr X_{\Sigma,11}+2t\tr J_0 X_\Sigma]$, where $X_{\Sigma,11}$ is the first diagonal block of $X_\Sigma$. Relative to the increased baseline, its only adverse contribution is bounded by $2\mu t(a_0^2+y^2)$ by Eq.~\eqref{eq:cross}. The displacement coefficient is at most $(1+t)^2[(\delta+\eta u_N)^{-1}+\mu]$, strictly below $\lambda_0$ for sufficiently small $t$. Thus Eq.~\eqref{eq:loc} persists. Continuity in the response follows from Eq.~\eqref{eq:lip} and $|\tr\Gamma(D^\dagger D-D'^\dagger D')|\le N(\|D\|+\|D'\|)\|D-D'\|$. The proof of Eq.~\eqref{eq:cost} is unaltered.  \textit{Balancing the two banks.} At $V=0$ in the block notation of Sec.~V, the extra term divided by $\mu$ (when $\mu>0$) is \[  \fr{(D_0+sQ)K}^2+s\fr{RK}^2+s\fr{gR^\dagger F}^2 . \] Since $[J,H]=0$, the first square shifts the coefficient of $2s\tr XAB$ and the matrix $M_0$ exactly as above. The second changes the forward coefficient to $l$, giving $2AB+lR^\dagger R=LI+sT_1$. The last is $O(sf^2)$. For nonzero $V$, the extra square adds $\mu d_jg_{jj}$ to the coefficient of $2\sqrt{s}\,\re(\overline K_{ij}V_{ia}\overline R_{aj})$. The total coefficient becomes \[  l d_jg_{jj}-\frac{\eta}{\delta}(1+g_{jj})(\delta d_i-\eta d_j), \] which vanishes on opposite signs. The quadratic coefficient of $\fr{D_0V}^2$ becomes $1/\delta-\eta+\mu$. Its cost against $2\lambda_0 y^2$ remains strictly positive at $t=0$ and hence for small $t$. All other new terms are bounded by a constant times $sy^2+\sqrt s\,fy+\sqrt s\,a_0y+s^{3/2}y$, by expanding the four blocks of $D_\Sigma K_\Sigma$.  \textit{The surviving graph term.} There is no new $K,F$ cross term at $V=0$. Completing the same square in $F$ gives $\eta^2s^2\fr{RKR^\T}^2/\lambda_0$. Contracting the two factors of $R^\dagger R$ introduces precisely $l^{-2}$, already included in $\alpha_0$. This gives Eq.~\eqref{eq:calibrated} with the displayed positive $\gamma$ and $\lambda_s=\lambda_0+sL$. The trial has the same projection estimate since $R,g$ are bounded and the shift still makes $W_{12}=0$ at $V=F=0$. The brightness and phase estimates of Sec.~\ref{sec:gap} therefore give Eq.~\eqref{eq:gap} for $\sup \F_\mu/N$ with the updated constants. With $\mu=0$ these expressions recover the original coefficients. All bounds allow dependence on $\mu$. Choose $a$ so the uniform error in Eq.~\eqref{eq:weighted} uses less than a quarter of the resulting separation. The positive common factor $4a^2j^2$ preserves relative accuracy.  \sub{Exact joint calibration and finite descriptions} Alternatively prescribe any $0<\sigma<1$ and choose $p$ small enough for $d(1-p)>\sigma$. Write \[  Z=\frac{a^2j^2\mu}{4\sigma^2}D^\dagger D,\qquad C=(I+Z)^{-1},\qquad  pB_1=-\ii aDC,\qquad  (1-p)B_0=d^{-1}[\sigma(I-Z)+\ii ajD]C . \] The rotated calibrated blocks are $\sigma(I-Z)C$ and $-\ii aj\sqrt\mu DC$. Since $(I-Z)^2+4Z=(I+Z)^2$, their joint Gram matrix is exactly $\sigma^2I$. Both arms are strict contractions for sufficiently small fixed $a$. The normalized derivative $\dot M_\chi(0)/(aj)$ now has $DC$ in place of $D$, with $\|DC-D\|=O(a^2)$. The same argument applies.  For fixed rational $N,\tau,\chi$ the first construction uses rational $p,a$ and rational complex arm entries after rounding $D$ as in Sec.~\ref{sec:gap}. For rational $\sigma$ and $0<\chi<1$, take rational $d>1$ sufficiently close to one and $p=(d^2-1)/(d^2-1+\chi)$. Then $j,\mu$ are rational and the second construction uses rational matrix inversion with polynomial bit length~\cite{Bareiss}. For $\chi=0$ the original construction suffices. For each fixed real $\chi<1$ the first reduction still uses only fixed-precision approximations to the scalar coefficients in the weighted design as in Sec.~\ref{sec:gap}, with $\chi$ a device constant. Exact joint calibration for arbitrary real constants presumes the displayed fixed constants are available in the arm description.  \textit{Full collection.} At $\chi=1$, $u^\T v=0$ and the normalization in Eq.~\eqref{eq:weighted} is unavailable. Undoing the recombiner preserves the QFI and gives \[  M_1^\dagger M_1=(1-p)B_0^\dagger B_0+pB_1^\dagger B_1 . \] The phase can redistribute the surviving photons without changing their total number distribution, since the phase generator commutes with total photon number. Uniform survival means that this matrix is scalar, a different condition from $T_{\rm MZ}(0)=\tau I$. No hardness conclusion at $\chi=1$ follows from this proof.